\documentclass[12pt,notitlepage]{article}
\usepackage{amsmath,amssymb,bm}
\usepackage{amsthm}
\usepackage{graphicx}
\usepackage{tikz}
\usepackage{pgfplots}
\pgfplotsset{compat=1.18}
\usepackage[letterpaper,includehead,margin=1.25in]{geometry}
\usepackage[onehalfspacing]{setspace}
\usepackage{xcolor}
\usepackage{enumerate}
\usepackage{enumitem}

\usepackage{chngcntr}

\allowdisplaybreaks
\usepackage{natbib}
\usepackage{hyperref}
\hypersetup{
  colorlinks=true,
  citecolor=blue,
  linkcolor=blue,
  urlcolor=cyan,
  pdftitle={Hilbert Elasticity},
  pdfauthor={Zhigang Cao and Sijie Wang},
}

\newtheorem{theorem}{Theorem}
\newtheorem{proposition}{Proposition}
\newtheorem{lemma}{Lemma}
\newtheorem{corollary}{Corollary}

\theoremstyle{definition}
\newtheorem{definition}{Definition}

\newtheorem{remark}{Remark}

\newcommand{\R}{\mathbb R}
\newcommand{\one}{\mathbf 1}
\newcommand{\x}{\mathbf x}
\newcommand{\y}{\mathbf y}
\newcommand{\p}{\mathbf p}
\newcommand{\z}{\mathbf z}
\newcommand{\uu}{\mathbf u}

\newcommand{\hicks}{\mathbf h}
\newcommand{\E}{\mathcal E}
 \newcommand{\HE}{\mathrm{HE}}
\newcommand{\osc}{\operatorname{osc}}
\newcommand{\diag}{\operatorname{diag}}

\newcommand{\D}{\mathrm d}

\DeclareMathOperator{\rhoo}{\rho}

\title{Hilbert Elasticity\thanks{School of Economics and Management, Beijing Jiaotong University, Beijing 100044, China.
Email: \href{mailto:zgcao@bjtu.edu.cn}{zgcao@bjtu.edu.cn} (Zhigang Cao) and \href{mailto:stillwang@bjtu.edu.cn}{stillwang@bjtu.edu.cn} (Sijie Wang, corresponding author).
The authors contribute equally to the paper and are listed in alphabetical order. We thank Yige Duan, Yan Liu, Zhuoran Lu, Weicheng Min, Ning Sun, Rui Zhang, Yu Zhou and Kunfu Zhu for helpful discussions.  We are grateful to ChatGPT and Gemini for extensive discussions. All errors are our own.}}
\author{Zhigang Cao\and Sijie Wang}
\date{\today}

\begin{document}

\maketitle

\begin{abstract}We introduce the Hilbert elasticity as a  generalization of the Hicks elasticity of substitution. We provide simple characterization and closed-form formulas for computing the Hilbert elasticity. Applying the contraction mapping theory on the Hilbert metric, we demonstrate that self-mappings on the strictly positive space with Hilbert elasticity below one admits a unique fixed-ray.  For the CES exchange economy in general equilibrium, we obtain a uniqueness condition  combining preference heterogeneity, endowment heterogeneity, and substitution strength.  For the  universal gravity model in international trade,  we obtain a uniqueness condition  combining geography kernel and the spectral radius of gravity constants matrix,  addressing an open problem in this field.
\end{abstract}


\begin{quote}
\raggedleft
\textit{We must know. We will know.}\\
--- \citet{Hilbert1930}
\end{quote}

\section{Introduction}
While the existence of Walrasian equilibrium is well established \citep{ArrowDebreu1954,McKenzie59} and serves as the foundational mathematical benchmark of modern economics, the companion question of uniqueness remains a long-standing challenging problem in general equilibrium theory \citep{wald51,Gorman1953,arrow1971general,kirman1989intrinsic,kehoe1998uniqueness,TodaWalsh2024}. General equilibrium models serve as the workhorse framework for quantitative analysis across macroeconomics, international trade, and spatial economics. In these settings, equilibrium multiplicity renders policy evaluations and counterfactual predictions sensitive to equilibrium selection. Consequently, uniqueness is not merely of theoretical interest, but also a central challenge for applied economics.

The difficulty comes from aggregation. Even in the benchmark exchange economy, a price change may
induce substitution  and at the same time revalue the
consumer's endowments. The resulting redistribution of purchasing power
can reinforce or offset substitution, depending jointly on preferences
and net trading positions. Individual optimization therefore need not
produce aggregate demand satisfying the weak axiom of revealed preference
or gross substitutability, two classical conditions that guarantee uniqueness of equilibrium. The Sonnenschein--Mantel--Debreu results make
the general obstacle precise: individual rationality leaves considerable
freedom in the shape of aggregate excess demand
\citep{Sonnenschein1972,Mantel1974,Debreu1974}. Thus useful uniqueness
conditions must impose additional economic structure to primitives. 

We focus on a pure exchange economy with CES demand, a central benchmark in the literature. Alongside gross substitutability \citep{wald51}—which, unlike in the general setting, survives aggregation in exchange economies—existing uniqueness results fall into two broad categories requiring consumers to have either sufficiently close preferences or sufficiently close endowment distributions. The two classical benchmarks in this vein are identical homothetic preferences \citep{Gorman1953} and proportional endowments with possibly heterogeneous homothetic preferences \citep{Eisenberg1961,Chipman1974}.

We establish, for the first time to the best of our knowledge, a sufficient condition that   nests two classical results as special cases. Our condition relies on an index that measures  substitution across products, as well as preference heterogeneity and endowment heterogeneity of consumers. Mathematically, our approach is a variant of the Banach contraction mapping theory adapted for a novel metric, the Hilbert metric.

Our basic idea comes from the simple fact that the relevant notion of uniqueness in general equilibrium theory is not genuine uniqueness, but uniqueness up to scale. Consequently, the fundamental equilibrium object is a \emph{fixed ray} rather than a \emph{fixed point}. Although the notion of price rays in economics dates back at least to \citet{ArrowBlockHurwicz1959}, rays have largely been invoked informally. We analyze rays directly as elements of a projective metric space.\footnote{A notable exception is \citet{joosten2011evolutionary}, who explicitly utilize rays to analyze evolutionary dynamics.}

All positive vectors on a ray have the same ratios between corresponding pairs of components, and thus a suitable metric should assign zero distance to such vectors. We demonstrate that Hilbert's projective metric is a perfect choice.  This metric plays a central role in Perron--Frobenius theory and its nonlinear extensions \citep{LemmensNussbaum2012} (recall that the uniqueness of the Perron–Frobenius eigenvector is in the sense of up-to-scale). Although the Perron-Frobenius theory is known to the economic literature early enough and still plays an important role in the frontier literature \citep{Debreu53,Golub2026}, Hilbert metric does not attract much attention \citep{Kohlberg82,bidard1996monotonicity}.

\subsection{Contributions}
The contributions of this paper are twofold. First, we develop a new framework for studying the up-to-scale uniqueness of fixed points and equilibria. As a byproduct, we generalize  the classical Hicks elasticity of substitution. Second, we demonstrate usefulness of the framework through three applications, the first two of whom are exchange economies with CES demand and a benchmark gravity model in international trade. The third application is on the universal gravity model and needs an extension of our basic framework.

For two positive vectors, their Hilbert distance measures the logarithmic spread between their extreme component-wise ratios; the distance is zero if and only if the two vectors are proportional (or equivalently on the same ray). Though Hilbert metric is not a genuine metric for general domains, it is indeed a genuine complete metric for the space of positive rays. Thus the general Banach contraction mapping theory is applicable and can be used to prove the existence and uniqueness of fixed rays. Building on this geometry, the Hilbert elasticity of a mapping captures its worst-case projective sensitivity—that is, how much relative variation in inputs can stretch or compress relative variation in outputs. 
For a continuously differentiable self-map on the space of positive rays, we show that the Hilbert elasticity  has a direct expression in ordinary elasticities. Let
$\E^F_{ij}(\x)=\partial\ln F_i(\x)/\partial\ln x_j$ be the partial elasticities, the Hilbert elasticity of $F$ at $\x$ has the following closed-form formula
\[
 \HE_F(\x)
 =\frac12\max_{r,s}\sum_j
       \left|\E^F_{rj}(\x)-\E^F_{sj}(\x)\right|.
\]

Hilbert elasticity coincides with the Doeblin contraction coefficient, which  plays a fundamental role in the Markov chain theory. It measures some dispersion of the partial elasticity matrix $\E^F(\x)$ and is also fundamental in our framework. When $F$ is linear and there exists a positive matrix $A$ such that $F(\x)=A\x$,  the supremum of $\HE_F(\x)$ is precisely the Birkhoff contraction ratio w.r.t. $A$, denoted $\tau(A)$. The ratio $\tau(A)$ lies in $(0,1)$ and can be computed directly from the entries of $A$. This ratio often appear in various nonlinear $F$ of different settings and is critical  in all of our applications.

Hilbert elasticity extends the classical elasticity of substitution
beyond two dimensions and is a global rather than  pairwise measure. Most importantly, it is the local Lipchitz modulus of $F$ under Hilbert metric. Thus a uniform Hilbert elasticity below one (accompanied with some mild regularity conditions) yields existence and uniqueness
of a fixed ray of $F$. 

The first application addresses a pure-exchange economy with finitely many
goods and consumers, providing an answer to the question raised in the motivation. Consumers have CES preferences with elasticity
of substitution $\sigma>0$ but may differ in tastes and endowments.
Let $B$ denote
the matrix of taste weights and $E$ the matrix of endowments.
Their Birkhoff  coefficients $\tau(B)$ and $\tau(E)$ measure consumers' preference heterogeneity and
endowment heterogeneity, respectively. We focus on a multiplicative t\^{a}tonnement, whose fixed point corresponds to equilibrium price vector,  and prove that competitive equilibrium exists and its price vectors are unique up to scale whenever
\[
 \sigma>
\frac{\tau(B)\bigl[\tau(E)+\tau(B)\bigr]}{1+\tau(B)^2}.
\]
The condition holds automatically when either goods are gross substitutes ($\sigma\geq1$), or  consumers have common relative tastes ($\tau(B)=0$).

The second application studies a benchmark gravity model in international trade. For  this model, we show that the global Hilbert
elasticity of a  multiplicative t\^{a}tonnement resembling the one in the first application 
depends on the collect productivity and bilateral trade-cost shifters matrix
and is upper-bounded by 1. Thus up-to-scale uniqueness is obtained without imposing any additional condition. In the original proof by 
\cite{alvarez2007general}, uniqueness reduces to  gross-substitutes, and existence is proved separately. Our framework also implies global stability and  a global convergence rate, which are not known in the previous literature.

The third application studies the universal-gravity model of \citet{AllenArkolakisTakahashi2020}. In this setting, 
the demand and supply elasticities are uniform across all countries, and  determine a two-by-two exponent matrix $A$. The collect productivity
and bilateral trade-cost shifters matrix $K$ is also referred to as geography kernel.  We restrict our attention to a positive $K$ (which could be understood as that all products are tradable). With this restriction, for given $A$, it is known that equilibrium is unique  up-to-scale  for all geography kernel $K$ if and only if $\rhoo(|A|)\leq1$ \citep{AllenArkolakisTakahashi2020,allen2024equilibrium}.\footnote{The ``if'' part is proved in \cite{AllenArkolakisTakahashi2020}. The ``only if'' part is proved in \citet[Theorem~1(iii)]{allen2024equilibrium}.}
However, \citet[Section~6.5]{Allen25} observe that 
the equilibrium may still be unique even if $\rhoo(|A|)>1$.
We provide such a sufficient condition for a
\emph{given} geography to have a unique equilibrium.

\subsection{Related Literature}
\paragraph{Elasticity and Equilibrium.} This paper builds on \cite{CaoWangZhu2026}, which adapts elasticity via Thompson's metric to establish equilibrium uniqueness across a broad class of game-theoretic problems. Here, we employ the closely related Hilbert projective metric to generalize Hicks's elasticity of substitution into Hilbert elasticity, applying it to establish equilibrium uniqueness (up to scale) in general equilibrium theory. Together, these two papers lay the groundwork for a broader elasticity-based analysis of equilibria and point toward other useful metrics for future research.

\paragraph{Hilbert metric in economics.}
Projective methods have been used to study balanced growth and production
prices \citep{Krause1986,DanaEtAl1989} and to establish convergence of a
risk-sharing algorithm \citep{PazderaEtAl2017}. Applying the classical
row-difference formula \eqref{eq:dobrushin} to the elasticity matrix
of $F$ compares the responses of $\ln F_r$ and $\ln F_s$ to the same
change in $\ln\x$
\citep{GaubertQu2014}. Unlike the level-based elasticity of
\citet{CaoWangZhu2026}, this comparison cancels common proportional
responses. We bound the remaining differences using tastes and endowments
in exchange and bilateral trade costs in gravity.

\paragraph{Other generalizations of Hick elasticity.} Hicks elasticity. With more goods, each Morishima elasticity describes how
one compensated demand ratio responds to a change in one price. 
For compensated CES demand
the coefficient is the usual elasticity of substitution $\sigma$; for the
corresponding marginal-product map it is $1/\sigma$. The measure therefore
does not replace the Allen--Uzawa or Morishima elasticities, which answer
pairwise questions. It instead captures the worst relative response of the
entire system, the object needed for a global contraction argument
\citep{Hicks1932,AllenHicks1934,McFadden1963,Uzawa1962,Morishima1967,BlackorbyRussell1989,Russell2020}.

\paragraph{Uniqueness in general equilibrium.}
Existence \citep{ArrowDebreu1954,McKenzie59} leaves open how many
relative price vectors clear markets. Individual demand places
few restrictions on aggregate excess demand
\citep{Sonnenschein1972,Mantel1974,Debreu1974}, motivating uniqueness
tests based directly on primitives \citep{kehoe1998uniqueness}.

In their survey of recent advances in equilibrium uniqueness,
\citet{TodaWalsh2024} discuss results for economies
with few consumers or goods. They hope that
``the joint restrictions on endowments and preferences from
this more stylized setting will help researchers find uniqueness
conditions applicable in quantitative macro and trade models.''

We take a step in this direction  in a CES exchange economy with
arbitrary finite numbers of goods and consumers. For a given $\sigma$,
Proposition~\ref{prop:GE} gives an explicit joint restriction
on the dispersion of tastes and endowments that guarantees
uniqueness. The restriction can hold even when $\sigma<1$ and
neither tastes nor endowments are proportional.

\paragraph{Elasticity and substitution.}
With many goods, substitution depends on which prices are allowed
to vary
\citep{Hicks1932,AllenHicks1934,McFadden1963,Uzawa1962,BlackorbyRussell1989,Russell2020}.
A Morishima elasticity \citep{Morishima1967} records the response of
a compensated demand ratio to a change in one price. Hilbert point
elasticity bounds all such responses in absolute value and allows
simultaneous price changes. With two goods it coincides with the Hicks
elasticity of substitution. For a constant-returns CES technology,
relative marginal products respond to relative inputs with Hilbert
elasticity $1/\sigma$ (Online Appendix~\ref{app:classical-elasticities}).

\paragraph{Equilibrium in gravity and spatial models.}
\citet{AllenArkolakisTakahashi2020} give elasticity conditions for
uniqueness across trade geographies. For a broader class of spatial
systems, \citet{allen2024equilibrium} use the spectral radius of a matrix
of absolute elasticities to obtain a test valid across networks. We hold
the elasticities fixed and use bilateral trade costs to bound how much
relative price variation survives aggregation. The resulting test can
therefore establish uniqueness for a particular trade network even when
the elasticities alone give no such guarantee.
\section{Hilbert Metric}\label{sec:pre}

Throughout this paper, vectors are column ones, vector logarithms and powers are understood componentwise, 
$\one$ denotes the all-one vector, and $\x\gg0$ means $x_i>0$
for every $i$.

\begin{definition}[Hilbert distance]\label{def:hilbert}For any $\x,\y\in\mathbb R_{++}^n$, their Hilbert
(projective) distance is
$d_H(\x,\y) =\ln \max_i\frac{x_i}{y_i}-\ln \min_i\frac{x_i}{y_i}$. Equivalently,
\begin{equation}
    d_H(\x,\y)=
        \osc(\ln\x-\ln\y),
\end{equation}
where $\osc(\z)=\max_i z_i-\min_i z_i$ is the oscillation seminorm.\footnote{Other names include Hilbert's seminorm, Hopf's oscillation,
diameter and Tsitsiklis' Lyapunov function \citep{GaubertQu2014}.}
\end{definition} 

The oscillation seminorm is not a genuine norm, as $\osc(\z)=0$ if and only if all entries of $\z$ are equal. Thus
$d_H(\x,\y)=0$ if and only if $\x=t\y$ for some $t>0$, in which
case we write $\x\sim\y$. For $\x\gg0$, write
$[\x]=\{t\x:t>0\}$ for its ray.  Clearly, $[\x]=[\y]$ if and only if $\x\sim \y$. Since
$d_H(t_1\x,t_2\y)=d_H(\x,\y)$ for every $t_1,t_2>0$,
$d_H$ is a pseudometric on positive vectors. Luckily,  $d_H$ induces a genuine metric on
the space of rays $\mathbb V_n=\{[\x]:\x\in\R_{++}^n\}$.
Online Appendix~\ref{supp: pre} develops this geometry.

Though the oscillation  seminorm is not a genuine norm, we can still define a corresponding operator norm for constant-row-sum matrices.  For a matrix $A\in\R^{m\times n}$ with constant row sum $k$, so that
$A\one_n=k\one_m$, define the oscillation operator norm by
\begin{equation}
    \|A\|_{\osc}
    :=
    \sup_{\osc(\z)>0}
    \frac{\osc(A\z)}{\osc(\z)}.
\end{equation}

 We restrict the definition to matrices with equal row sums, because, with unequal row sums, 
property regarding shifts  makes the supremum infinite. To see this, suppose $A\one_n$ is not proportional to $\one_m$. Then the displayed supremum is
infinite: a common shift in the inputs
leaves the output oscillation unchanged  but produces a nonconstant displacement in the output.  The oscillation norm is closely related to the $\ell_{\infty}$ norm, and its operator norm also has a similar form as stated below.

\begin{lemma}
\label{lem:row-difference}
If $A\one_n=k\one_m$, then
$\|A\|_{\osc}
    =\frac12\max_{1\leq r,s\leq m}\sum_{1\leq j\leq n}|A_{rj}-A_{sj}|$.
 \end{lemma}

\begin{proof}
Write $A_r^\top$ for row $r$ of $A$. By homogeneity and finiteness
of the set of row pairs,
\[
 \|A\|_{\osc}
 =\sup_{\osc(\z)\leq1}\osc(A\z)
 =\max_{r,s}\sup_{\osc(\z)\leq1}|(A_r-A_s)^\top\z|.
\]
Since $(A_r-A_s)^\top\one=0$, Lemma~\ref{lem:semi} gives
$\tfrac12\|A_r-A_s\|_1$ for the inner supremum. Maximizing over
row pairs proves the claim.
\end{proof}

The coefficient in Lemma~\ref{lem:row-difference}
\begin{equation}\label{eq:dobrushin}
 \delta(A)=\frac12\max_{1\leq r,s\leq m}\sum_{j=1}^n|A_{rj}-A_{sj}|
\end{equation}
is known as the Doeblin contraction
coefficient \citep[Section~1, equation~(1)]{GaubertQu2014}, which is usually for row-stochastic matrices. We use the
same notation for any matrix with constant row sum $k$, including
matrices with negative entries.\footnote{For any matrix with constant row sum $k$,
$\min_{r,s}\sum_j\min\{A_{rj},A_{sj}\}=k-\delta(A)$ (see Online Appendix~\ref{app:matrix-tools}).
For a row-stochastic matrix, \citet[Section~4.2.3]{sargent2024economic} call  $1-\delta(A)$ the Markov--Dobrushin coefficient.}

\section{Hilbert Elasticity}

Section~\ref{sec:pre} measures the distance between two positive rays. We now ask
how a map $F:\mathbb R_{++}^n\to\mathbb R_{++}^m$ changes that distance.\footnote{Throughout the paper, we
take $n,m\geq2$. In one dimension all positive vectors are proportional,
so their Hilbert distance is zero by Definition~\ref{def:hilbert}.}
For this comparison to depend only on the two rays, replacing $\x$
by $t\x$ must leave the ray of $F(\x)$ unchanged, and hence we consider ray-preserving mappings defined below.

We call a mapping $F:\mathbb R_{++}^n\to\mathbb R_{++}^m$
\emph{ray-preserving} if there exists a function
$\mu:\mathbb R_{++}\times\mathbb R_{++}^n\to\mathbb R_{++}$ with
$F(t\x)=\mu(t,\x)F(\x)$ for every $t>0$ and $\x\gg0$.
Such a map induces $[\x]\mapsto[F(\x)]$ from $\mathbb V_n$ to
$\mathbb V_m$. A homogeneous map of degree $r$ satisfies this
condition with $\mu(t,\x)=t^r$. Ray-preservation is more  general, as the scale factor may
depend on $\x$ as well.

\subsection{Arc and point elasticities}

\begin{definition}[Hilbert arc elasticity]\label{def:he}
Let $F:\mathbb R_{++}^n\to\mathbb R_{++}^m$ be ray-preserving.
For $\y,\z\in\R_{++}^n$ with $\y\not\sim\z$, the Hilbert arc
elasticity of $F$ is
\begin{equation}
 \HE_F(\y,\z)=\frac{d_H(F(\y),F(\z))}{d_H(\y,\z)}.
\end{equation}
\end{definition}

When $m=n=2$, ray preservation makes $F_1(\x)/F_2(\x)$ a function
of $x_1/x_2$, and
\[
 \HE_F(\y,\z)=
 \left|\frac{\ln\bigl(F_1(\y)/F_2(\y)\bigr)
           -\ln\bigl(F_1(\z)/F_2(\z)\bigr)}
          {\ln(y_1/y_2)-\ln(z_1/z_2)}\right|.
\]
The index measures the magnitude of the response and says nothing about direction. For
example, if $x_1/x_2$ doubles and $F_1(\x)/F_2(\x)$ halves, the
arc elasticity is 1 (rather than -1): the two ratios change by the same amount
in logarithms, but in opposite directions. 

The \emph{Hilbert point elasticity} at $\x\gg0$ is defined as the local
Lipschitz modulus on the space of rays
\begin{equation}
 \HE_F(\x)=\limsup_{\substack{\y,\z\to\x\\ \y\not\sim\z}}
                   \HE_F(\y,\z),
\end{equation}
where $\y$ and $\z$ approach $\x$ in Hilbert distance. It is also the approximation of related arc elasticities when the two points of the arcs approach to $\x$.

To relate this definition to the Hicks elasticity of substitution
\citep{Hicks1932}, let $f:\R_{++}^2\to\R_{++}$ be a $C^2$, strictly
quasiconcave production function, homogeneous of degree one, with
$\nabla f\gg0$. Its marginal-product map $F=\nabla f$ satisfies\footnote{We write $f_i= \partial f/\partial x_i$ and $f_{12}=\partial^2 f/\partial x_1\partial x_2$.}
\[
 \HE_F(\x)
 =\left|\frac{\D\ln(F_1(\x)/F_2(\x))}{\D\ln(x_1/x_2)}\right|
 =\left|\frac{f(\x)f_{12}(\x)}{f_1(\x)f_2(\x)}\right|.
\]
When $f_{12}(\x)\ne0$, this is the absolute reciprocal of the Hicks
elasticity of substitution. Thus the Hilbert elasticity  is a generalization of the absolute value of the Hicks elasticity of complements.
Online Appendix~\ref{app:classical-elasticities} derives this
formula, explains the role of degree-one homogeneity, and
shows how to recover the Hilbert elasticity of compensated
demand from pairwise Morishima elasticities of substitution.

For a continuously
differentiable ray-preserving $F:\mathbb R_{++}^n\to\mathbb R_{++}^m$, denote  its partial 
elasticity matrix $\E^F(\x)\in \R^{m\times n}$
as
\[
 \E^F_{ij}(\x)
 =\frac{\partial\ln F_i(\x)}{\partial\ln x_j}
 =\frac{x_j}{F_i(\x)}\frac{\partial F_i(\x)}{\partial x_j}.
\]
Ray preservation implies that all rows of $\E^F(\x)$ have the same sum
(Lemma~\ref{lem:general-euler} in the Online Appendix). Thus the
oscillation operator norm of $\E^F(\x)$ is well defined. We shall see that the Hilbert point elasticity is precisely the oscillation operator norm of the partial
elasticity matrix. 

\subsection{Global elasticity}\label{sec:global-elasticity}

For a ray-preserving map $F:\R_{++}^n\to\R_{++}^m$, what really matters for up-to-scale uniqueness of fixed points   is its
\emph{global Hilbert elasticity}, defined as
\[
 \overline{\HE}_F=\sup_{\y\not\sim\z}\HE_F(\y,\z).
\]
For $c\geq0$, the bound $\overline{\HE}_F\leq c$ holds if and only if
$d_H(F(\y),F(\z))\leq c\,d_H(\y,\z)$ for all $\y,\z\gg0$.
For continuously differentiable maps, we can compute this global bound from the
responses to local changes in relative inputs.

\begin{proposition}\label{prop:calculation}
Let $F:\mathbb R_{++}^n\to\mathbb R_{++}^m$ be continuously differentiable and ray-preserving.
For every $\x\in \mathbb R_{++}^n$, we have
\[
 \HE_F(\x)=\|\E^F(\x)\|_{\osc}
 =\frac12\max_{r,s}\sum_j
       |\E^F_{rj}(\x)-\E^F_{sj}(\x)|.
\]
Moreover,
\( \overline{\HE}_F
 =\sup_{\x\gg0}\HE_F(\x)
 =\sup_{\x\gg0}\delta\bigl(\E^F(\x)\bigr).
\)
\end{proposition}

\begin{proof}
See Appendix~\ref{app:th1pf}.
\end{proof}

A striking and useful mathematical result is when $F$ is a linear mapping determined by a nonnegative matrix $A=(a_{ij})\in\mathbb R_{+}^{m\times n}$: $F(\x)=A\x$. Note that the elasticity matrix $\E^{A}(\x)$ is
row-stochastic: $(\E^A(\x))_{ij}=a_{ij}x_j/\sum_k a_{ik}x_k$. In this case, we write $\HE_A$ for the Hilbert
elasticity of the linear map and  \(\overline{\HE}_A\)
the related global elasticity.
Following
\citet{LemmensNussbaum2012}, define the cross-ratio and Birkhoff
contraction coefficient by
\[
 R(A)=\max_{\substack{r,s,j,k\\a_{rj}a_{sk}>0}}
       \frac{a_{rj}a_{sk}}{a_{rk}a_{sj}},
 \qquad
 \tau(A)=\frac{\sqrt{R(A)}-1}{\sqrt{R(A)}+1}.
\]
 A positive numerator over a zero denominator gives $R(A)=+\infty$,
in which case we set $\tau(A)=1$. With this convention, \(R(A)\) and \(\tau(A)\) are defined for every nonzero nonnegative matrix.

\begin{lemma}[Birkhoff--Hopf theorem]\label{lem:birkhopf}
For a nonnegative matrix $A$ with no zero row, the global Hilbert
elasticity of $\x\mapsto A\x$ is $\overline{\HE}_A=\tau(A)$.
Moreover, $\tau(D_1AD_2)=\tau(A)=\tau(A^\top)$ for positive
diagonal matrices $D_1,D_2$ of compatible dimensions.
\end{lemma}

\begin{proof}
For $A\gg0$, the first claim follows from the Birkhoff--Hopf theorem
\citep{Birkhoff1957,Bushell1973}. Since positive row and
column scalings cancel in every cross-ratio, and transposition
interchanges the row and column indices, the second claim is also correct.
\end{proof}


Observe that $\tau(A)\in [0,1],$
with 0 obtained when $A$ is rank 1, and 1 obtained when $a_{rj}a_{sk}>0$ and $a_{rk}a_{sj}=0$ for some $r,s,j,k$. Strict positivity of $A$ is sufficient but not necessary for
$\tau(A)<1$.  Strict positivity ensures contraction
in one step.  However, even if $\tau(A)=1$, a square matrix
may contract Hilbert distance after several steps.
If $\tau(A^\ell)<1$ for some $\ell\geq2$, then $A^k\x$
converges in Hilbert distance to the same ray for every $\x\gg0$
(See more details in Online Appendix~\ref{app:nonnegative-linear}). The Birkhoff–Hopf Theorem is useful even when $F$ is nonlinear.

\section{Fixed Rays and Fixed Points}
\label{sec:raypoint}

In this section, we consider a  ray-preserving self-mapping on the positive space $F:\mathbb R_{++}^n\to\mathbb R_{++}^n$.  A ray $[\x^*]$ is a
\emph{fixed ray} if $F(\x)\sim\x$ for every $\x\in[\x^*]$.
By ray preservation, it suffices to check $F(\x^*)=\lambda\x^*$
for one representative $\x^*$ and some $\lambda>0$.
The multiplier $\lambda$ may depend on the representative.

Banach's theorem applies to contractions on rays because $d_H$
is complete on the space of rays (Lemma~\ref{lem:hilbert-log-quotient} in Online Appendix).
Let $F^0$ be the identity and $F^{k+1}=F\circ F^k$
for every integer $k\geq0$.
Given an initial vector $\x^0\gg0$, the iterates of $F$
are $\x^k=F^k(\x^0)$, $k\in \mathbb{N}_0$.

\begin{theorem}\label{thm:ray}
Let $F:\R_{++}^n\to\R_{++}^n$ be ray-preserving with
$c=\overline{\HE}_F<1$. Then $F$ has a unique fixed ray $[\x^*]$.
From every $\x^0\gg0$, the iterates converge geometrically
to $[\x^*]$ in Hilbert distance, with
$d_H(\x^k,\x^*)\leq c^k d_H(\x^0,\x^*)$ for all $k\geq1$.
\end{theorem}

\begin{proof}
See Appendix~\ref{app:ray-proof}.
\end{proof}

\begin{remark}The uniqueness of a fixed
ray does not imply the uniqueness of a  fixed point, and the existence of a fixed
ray does not imply the existence of a  fixed point.
The former part is clear. To see the latter part, consider a self-mapping on $\mathbb R_{++}^n$, 
$F(x_1,x_2)=(x_1+x_2,x_1+x_2)$. This mapping has 
$\overline{\HE}_F=0$ and hence a  unique fixed ray $[(1,1)]$. However, $F$ has no fixed point.    
\end{remark}

\begin{remark}\label{rem:convergence}
Theorem~\ref{thm:ray} does not guarantee convergence of the iterates
in the ordinary sense, even if $F$ has a unique fixed point.
For example, let $F:\R_{++}^2\to\R_{++}^2$ be given by
$F(\x)=x_1^{-1}\one$. Since every $F(\x)$ lies on $[\one]$,
$\overline{\HE}_F=0$. The unique fixed point is $\one$, but
the iterates starting at $t\one$ with $t\ne1$ alternate between
$t\one$ and $t^{-1}\one$.
\end{remark}

Despite of the above two remarks, it is easy to derive from Theorem \ref{thm:ray}  useful existence and uniqueness results for fixed points, as well as convergence properties in the standard sense. 
The following notions are standard in dynamical systems and related applied fields (e.g.,  \cite{BifulcoEtAl2026}). We say that the fixed points of $F$
are \emph{attractive} if, from every $\x^0\gg0$, the iterates
converge to some fixed point of $F$. The limit may depend on $\x^0$.
A fixed point $\y$ is \emph{Lyapunov stable} if, for every $\varepsilon>0$,
there exists $\delta>0$ such that $\|\x^0-\y\|_\infty<\delta$ implies
$\|\x^k-\y\|_\infty<\varepsilon$ for all $k\geq0$.
A fixed point $\y$ is \emph{globally asymptotically stable}
if it is Lyapunov stable and $\x^k\to\y$ from every $\x^0\gg0$. Global asymptotic stability implies uniqueness of the fixed point.

\begin{corollary}\label{cor:raypoint}
Suppose $F$ is
homogeneous of degree $r$ with \(c=\overline{\HE}_F<1\). Choose any representative $\x^*$ of the
fixed ray and write $F(\x^*)=\lambda\x^*$.
\begin{enumerate}[label=\textup{(\roman*)},leftmargin=*,nosep]
\item If $r=1$, then $F$ has a fixed point, unique up to scale,
if and only if $\lambda=1$, in which case, if $F$ is locally
Lipschitz continuous, then every fixed point is Lyapunov stable.
From every $\x^0\gg0$, the iterates then converge to a fixed point
at a geometric rate of at most~$c$.

\item If $r\ne1$, then $F$ has a unique fixed point
$\y=\lambda^{1/(1-r)}\x^*$.
If $F$ is continuous, $\y$ is globally asymptotically stable
if and only if $|r|<1$.
\end{enumerate}
\end{corollary}

\begin{proof}
See Appendix~\ref{app:ray-proof}.
\end{proof}

In the subsequent  two applications, $F$ is homogeneous of $r=1$.
In this case, due to Corollary \ref{cor:raypoint}, the mapping has an infinitely many fixed points, which are on the same ray,  if $\lambda=1$; 
and there is no fixed point otherwise. In the exchange economy, we shall see that 
Walras' law implies $\lambda=1$ for a multiplicative tâtonnement; in the gravity model, the same
conclusion follows because world sales equal world labor income.

\section{App I: Exchange Economy}
\label{sec:ces}
Our first application concerns a pure exchange economy with CES preferences. 
We seek uniqueness conditions that can be checked from the substitution
elasticity, consumers' tastes, and consumers' endowments, a concern emphasized
by \cite{kehoe1998uniqueness}.\footnote{\cite{kehoe1998uniqueness} highlights the difficulty of ``translating these mathematical conditions into easy-to-check
and interpretable economic conditions'' and concludes that
``[m]ore research is obviously needed.''}
The application uses an unusual tâtonnement and a primitive bound on its Hilbert elasticity.

There are $N\geq2$ goods and $H\geq2$ consumers. Each consumer
$h=1,\dots,H$ has an endowment $\mathbf e_h\in\R_+^N\setminus\{\mathbf0\}$.
Let $E=(e_{hi})\in\R_+^{H\times N}$ be the endowment matrix and
$\overline{\mathbf e}$ the aggregate endowment, with
$\overline e_i=\sum_h e_{hi}>0$ for every good $i$.
At prices $\p\gg0$, consumer $h$ has income $w_h(\p)=\p^\top\mathbf e_h$.

Consumers have CES preferences with common substitution elasticity
$\sigma>0$ and taste matrix $B=(\beta_{hi})\in\R_{++}^{H\times N}$. To be specific,  consumer $h$'s utility is
\[
 u_h(\x_h)=\begin{cases}
 \left(\sum_i\beta_{hi}^{1/\sigma}
                   x_{hi}^{(\sigma-1)/\sigma}\right)^{\sigma/(\sigma-1)}& \sigma\neq 1\\
                   \prod_i x_{hi}^{\beta_{hi}/\sum_j\beta_{hj}} & \sigma=1
                   \end{cases}
                \]
For every $\sigma>0$, individual demand is
\begin{equation}
 x_{hi}(\p)= \frac{w_h(\p)\beta_{hi}p_i^{-\sigma}}
      {\sum_j\beta_{hj}p_j^{1-\sigma}}.
 \label{eq:ces-demand}
\end{equation}
Aggregate demand for good $i$ is $X_i(\p)=\sum_hx_{hi}(\p)$.

A competitive equilibrium consists of prices $\p^*\gg0$ and an
allocation $(\x_h^*)_{h=1}^H$ such that each $\x_h^*$ maximizes
$u_h$ over $\R_+^N$ subject to $\p^{*\top}\x_h\leq w_h(\p^*)$
and markets clear: $\sum_h x_{hi}^*=\overline e_i$ for every $i$. Prices are strictly positive because a free good would preclude an optimum for any consumer with positive
income, and such a consumer exists at any nonzero nonnegative price
vector since $\overline{\mathbf e}\gg0$.
By \eqref{eq:ces-demand}, a price vector $\p^*\gg0$ supports a
competitive equilibrium if and only if $X_i(\p^*)=\overline e_i$
for every $i$. As demands are homogeneous of
degree zero, all prices on the same ray support the same allocation.

Consider the multiplicative t\^atonnement
\begin{equation}
 F_i(\p)=p_i
 \left(\frac{X_i(\p)}{\overline e_i}\right)^{1/\sigma}.
 \label{eq:ces-map}
\end{equation}
By \eqref{eq:ces-demand}, $F$ is homogeneous of degree one and continuously
differentiable, hence locally Lipschitz continuous as required in
Corollary~\ref{cor:raypoint}(i).
The t\^atonnement preserves positive prices and raises the price of each
good in excess demand while lowering that of each good in excess
supply. The log price change equals the log demand-to-supply ratio
divided by $\sigma$. Thus $\sigma>1$ dampens the adjustment and
$\sigma<1$ amplifies it. At $\sigma=1$, $F$ coincides with the
power-method t\^atonnement (T1) of \citet{shikhman2018power}.\footnote{Their Theorem~4(a) establishes geometric convergence of (T1) under
connectivity conditions that hold when $B\gg0$.
Proposition~\ref{prop:GE} recovers this convergence in the Cobb--Douglas
case with the explicit Hilbert bound $\tau(B)\tau(E)$ and gives a
sufficient condition for geometric convergence beyond Cobb--Douglas.}


\begin{proposition}
The multiplicative tâtonnement \eqref{eq:ces-map} satisfies\label{prop:GE}
\( \overline{\HE}_F \leq c_{\mathrm{CES}}
 = \tau(B)\bigl[\tau(E)+|\sigma-1|\tau(B)\bigr]/{\sigma}.
\)
Consequently, if
\begin{equation}\label{eq:GE}
 \sigma>\frac{\tau(B)\bigl[\tau(E)+\tau(B)\bigr]}{1+\tau(B)^2},
\end{equation}
then a competitive equilibrium exists and prices are unique up to scale.
Under \eqref{eq:GE}, every equilibrium price  is Lyapunov
stable and, from every $\p^0\gg0$, the iterates
$\p^{k+1}=F(\p^k)$ converge
to an equilibrium price at a geometric rate of at most $c_{\mathrm{CES}}<1$.
\end{proposition}

\begin{proof}
See Appendix~\ref{app:ces}.
\end{proof}

Condition~\eqref{eq:GE} relates the substitution elasticity to
dispersion in tastes and endowments. Smaller values of $\tau(B)$ and
$\tau(E)$ lower the threshold for $\sigma$. Since $\tau(B)<1$ and
$\tau(E)\leq1$, the threshold is strictly below one. It therefore
allows for goods that are gross complements and
recovers two classical results.

\begin{corollary}\label{cor:taste}
Suppose $\beta_{hi} = a_h b_i$ for some $a_h, b_i > 0$. Then for every $\sigma > 0$ and arbitrary endowments, a competitive equilibrium exists and its price vector is unique up to scale.
\end{corollary}

\begin{corollary}\label{cor:ces-gs}
For $\sigma \geq 1$ and arbitrary admissible tastes and endowments, a competitive equilibrium exists and its price vector is unique up to scale.
\end{corollary}

Price changes can redistribute income across consumers. With
proportional tastes (Corollary~\ref{cor:taste}), redistribution
leaves aggregate demand unchanged at given prices because consumers
spend each additional dollar in the same proportions \citep{Gorman1953}.
With proportional endowments, price changes leave income shares
unchanged \citep{Eisenberg1961,Chipman1974}. In either case,
aggregate demand is that of a representative consumer and thus satisfies
the weak axiom of revealed preference.\footnote{Under the weak axiom,
the set of equilibrium prices on the unit simplex is convex. In a
regular economy it is also discrete, so it contains at most one point.}

For $\sigma\geq1$ (Corollary~\ref{cor:ces-gs}), gross substitutability
ensures uniqueness: raising the price of one good increases aggregate
demand for every other good. For $\sigma<1$, how much heterogeneity
can we allow and still guarantee uniqueness?\footnote{In their two-good
model, \citet[p.~271]{GeanakoplosWalsh2018} suggest that ``downward
sloping market demand still holds provided there isn't `too much'
heterogeneity'' in endowments.}
Proposition~\ref{prop:GE} quantifies the trade-off: for a given
$\sigma<1$, a smaller $\tau(B)$ can offset a larger $\tau(E)$
in \eqref{eq:GE}. Neither tastes nor endowments need be proportional.

\begin{remark}
Condition~\eqref{eq:GE} is sufficient but not necessary. In particular, \citet{Eisenberg1961} and \citet{Chipman1974} show that proportional endowments ($\tau(E) = 0$) guarantee uniqueness for every $\sigma > 0$, whereas \eqref{eq:GE} still requires $\sigma > \tau(B)^2 / \bigl(1 + \tau(B)^2\bigr)$ (which holds automatically for $\sigma > 1/2$, regardless of preference heterogeneity). Condition~\eqref{eq:GE}, however, guarantees more than uniqueness:
it also ensures Lyapunov stability 
and geometric convergence. While there remains considerable scope for
sharper uniqueness conditions, quantifying departures from
endowment proportionality through $\tau(E)$ is an important
first step in this direction.
\end{remark}

\section{App II: Gravity Model}
\label{sec:gravity-hilbert}

We consider a  canonical single-factor structural gravity model, borrowed from \cite{AllenArkolakis2015}, which nests standard 
Armington \citep{Anderson1979, AndersonVanWincoop2003}, Ricardian \citep{eaton2002technology}, 
Melitz--Pareto \citep{chaney2008distorted}  and \cite{arkolakis2012new}. Rather than establishing a new qualitative uniqueness result, our contribution here is a quantitative global convergence bound for a simple iterative wage updating process.

Consider an economy with $n \geq 2$ countries. Each country $i$ has fixed labor supply $L_i > 0$ and earns a positive wage $w_i$, so its total expenditure is $w_i L_i$. Let $K = (K_{ij}) \gg 0$ denote the bilateral trade kernel collecting productivity and bilateral trade-cost shifters, and let $a > 0$ be the trade elasticity. Given a wage vector $\mathbf{w} \in \mathbb{R}_{++}^n$, the bilateral expenditure matrix $X(\mathbf{w}) \in \mathbb{R}_{++}^{n \times n}$---whose $(i,j)$ entry records destination $j$'s spending on goods from origin $i$---is given by
\[
 X_{ij}(\mathbf{w})
 = \frac{K_{ij} w_i^{-a}}{D_j(\mathbf{w})} w_j L_j,
\]
where $D_j(\mathbf{w}) = \sum_{k=1}^n K_{kj} w_k^{-a}$ is destination $j$'s inverse price index (raised to the power $a$), also known in trade theory as its inward multilateral resistance or consumer market access.

This gravity equation expresses destination $j$'s spending on goods from origin $i$ as the product of destination $j$'s total expenditure, $w_j L_j$, and origin $i$'s share of destination $j$'s market, $K_{ij} w_i^{-a} / D_j(\mathbf{w})$. The numerator $K_{ij} w_i^{-a}$ captures origin $i$'s bilateral competitiveness in market $j$, which rises with productivity and trade ease ($K_{ij}$) and declines with its wage ($w_i$) at elasticity $a$. Normalizing by $D_j(\mathbf{w})$ ensures that bilateral trade depends on relative rather than absolute costs: origin $i$ captures a larger share of destination $j$'s spending only to the extent that it is more competitive than the alternative suppliers serving $j$.

A competitive equilibrium is a wage vector $\mathbf{w} \in \mathbb{R}_{++}^n$ satisfying the market-clearing conditions $\sum_{j=1}^n X_{ij}(\mathbf{w}) = w_i L_i$ for all $i$. Rearranging these equations yields the following  wage updating process $F : \mathbb{R}_{++}^n \to \mathbb{R}_{++}^n$, defined by
\begin{equation}
 F_i(\mathbf{w})
 = \left[\frac{1}{L_i} \sum_{j=1}^n K_{ij}
         \frac{w_j L_j}{D_j(\mathbf{w})}\right]^{1/(1+a)}.
 \label{eq:gravity-F}
\end{equation}
A wage vector $\mathbf w\gg0$ is an equilibrium if and only if
$F(\mathbf w)=\mathbf w$.
To compare wages at a common scale, let
$g(\mathbf w)=(\prod_i w_i)^{1/n}$ and
$\pi(\mathbf w)=\mathbf w/g(\mathbf w)$.

\begin{proposition}\label{prop:gravity-hilbert}
Suppose $\mathbf L=(L_i)_{i=1}^n\gg0$, $K\gg0$ and $a>0$. The wage update
\eqref{eq:gravity-F} satisfies
\[
 \overline{\HE}_F
 \leq c_K=\tau(K)\frac{1+a\tau(K)}{1+a}<1.
\]
Consequently, equilibrium wages are unique up to scale.
Every equilibrium wage vector is Lyapunov stable.
From every $\mathbf w^0\gg0$, the iterates $\mathbf w^{k+1}=F(\mathbf w^k)$
converge to an equilibrium wage vector at a geometric rate of at most $c_K$.
\end{proposition}

\begin{proof}
See Appendix~\ref{app:sec-gravity}.
\end{proof}

On a fixed ray, all wages change by the same factor $\lambda$.
By \eqref{eq:gravity-F}, each country's sales then equal
$\lambda^{1+a}$ times its wage bill. Since world sales equal
world labor income, $\lambda=1$. Thus every wage vector on
the fixed ray is an equilibrium. Since the wage map is continuously differentiable and
homogeneous of degree one, Corollary~\ref{cor:raypoint}(i) also gives
convergence of wages, not just wage ratios.

\citet{alvarez2007general} use gross substitutability to establish
uniqueness. To understand what governs the speed of convergence,
consider two sets of trade shares. At wages $\mathbf w\gg0$, define
destination $j$'s import share from origin $k$ and origin $i$'s
sales share in destination $j$ by
\[
 P_{jk}(\mathbf{w}) = \frac{X_{kj}(\mathbf{w})}{w_j L_j},
 \qquad
 R_{ij}(\mathbf{w}) = \frac{X_{ij}(\mathbf{w})}{\sum_{\ell=1}^n X_{i\ell}(\mathbf{w})}.
\]

Using the Doeblin contraction coefficient in \eqref{eq:dobrushin},
Appendix~\ref{app:sec-gravity} gives the exact point elasticity
\[
 \HE_F(\mathbf{w})
 = \delta\!\left(R(\mathbf{w})
                 \frac{I_n + a P(\mathbf{w})}{1 + a}\right),
\]
where $I_n$ is the identity matrix. Import shares $P$ determine how
destination price indices respond to changes in wages. Sales shares
$R$ average the resulting expenditure responses across destinations.
Both $\delta(P(\mathbf w))$ and $\delta(R(\mathbf w))$ are bounded
by $\tau(K)$. Moreover, $\tau(X(\mathbf w))=\tau(K)$, so the rate
bound can be computed from bilateral expenditures, including
domestic sales, and the trade elasticity.

\section{Extension: Block Hilbert Elasticity}\label{sec:extension}
In the first two applications, a single ray describes all relative
prices. When several groups of variables can be rescaled independently,
each group has its own ray. Motivated by the universal gravity model
of \citet{AllenArkolakisTakahashi2020} and the approach of
\citet{allen2024equilibrium}, we extend Theorem~\ref{thm:ray} and
Corollary~\ref{cor:raypoint} to this setting.

Let $\mathcal X=\prod_{i=1}^s\R_{++}^{n_i}$, where $n_i\geq2$, and
write $\x=(\x_1,\ldots,\x_s)\in\mathcal X$. The \emph{multi-ray}
$([\x_1],\ldots,[\x_s])$ specifies all coordinate ratios within each
block and leaves the relative scales of the blocks unrestricted.
For example, $(\x_1,\x_2)$ and $(t_1\x_1,t_2\x_2)$ represent the
same multi-ray for all $t_1,t_2>0$, although the Hilbert distance
between the two concatenated vectors is $|\ln(t_1/t_2)|$.

\begin{definition}
A map $F=(F_1,\ldots,F_s):\mathcal X\to\mathcal X$ is
\emph{block-ray-preserving} if, for every $\x\in\mathcal X$,
$(t_1,\ldots,t_s)\in\R_{++}^s$ and $i=1,\ldots,s$, there is a scalar
$\mu_i(t_1,\ldots,t_s;\x)>0$ such that
\[
 F_i(t_1\x_1,\ldots,t_s\x_s)=\mu_i(t_1,\ldots,t_s;\x)F_i(\x).
\]
\end{definition}

Thus each output ray $[F_i(\x)]$ depends only on the input multi-ray.
For $s=1$, this is ordinary ray preservation. A map is
\emph{multi-homogeneous} with homogeneity matrix
$H=(h_{ij})\in\R^{s\times s}$ if the scalars take the form
\begin{equation}\label{eq:homomatrix}
 \mu_i(t_1,\ldots,t_s;\x)=\prod_{j=1}^s t_j^{h_{ij}}.
\end{equation}
We allow negative exponents and impose no order restriction on
$F$.\footnote{\citet{GautierTudiscoHein2019} study order-preserving
multi-homogeneous maps.}

A multi-ray $([\x_1^*],\ldots,[\x_s^*])$ is a \emph{fixed multi-ray}
of $F$ if $[F_i(\x)]=[\x_i^*]$ for every $i$ and every representative
$\x$ of that multi-ray. By block-ray preservation it suffices to
verify $F_i(\x^*)=\lambda_i\x_i^*$ for some $\lambda_i>0$ in each block
at one representative $\x^*$. The multipliers can differ across blocks
and depend on the representative.\footnote{If every block had one
coordinate, the fixed multi-ray condition would impose no restriction
on $F$: any two positive numbers are proportional, so
$[F_i(\x)]=[\x_i]=\R_{++}$ for every $i$ and every $\x\gg0$.
Every positive self-map would trivially have a unique fixed multi-ray.}

For weights $\boldsymbol\omega\gg0$ in $\R^s$, put
\[
 d_{\boldsymbol\omega}(\x,\y)
 =\max_{1\leq i\leq s}\frac{d_H(\x_i,\y_i)}{\omega_i}.
\]
This weighted distance is a pseudometric on profiles.
We have $d_{\boldsymbol\omega}(\x,\y)=0$ if and only if $\x$ and $\y$
represent the same multi-ray. Thus $d_{\boldsymbol\omega}$ induces
a metric on multi-rays. Increasing $\omega_i$ reduces the weight
assigned to differences in block $i$.

\begin{definition}\label{def:block-he}
The \emph{global block Hilbert elasticity} of a block-ray-preserving
self-map $F$ is the infimum of its Lipschitz constants over all
positive weights,
\[
 \overline{\HE}^{\mathrm{blk}}_F
 =\inf_{\boldsymbol\omega\gg0}
   \sup_{d_{\boldsymbol\omega}(\x,\y)>0}
   \frac{d_{\boldsymbol\omega}(F(\x),F(\y))}
        {d_{\boldsymbol\omega}(\x,\y)}.
\]
\end{definition}

\begin{theorem}\label{thm:multiray}
Let $F:\mathcal X\to\mathcal X$ be block-ray-preserving with
$c=\overline{\HE}^{\mathrm{blk}}_F<1$.
Then $F$ has a unique fixed multi-ray.
From every $\x^0\in\mathcal X$, the coordinate ratios within each
block converge geometrically to those on the fixed multi-ray.
\end{theorem}

\begin{proof}
See Appendix~\ref{app:fixed-multiray}.
\end{proof}

For every $q\in(c,1)$, there are weights $\boldsymbol\omega\gg0$
such that, for every $\x^0\in\mathcal X$ and every representative
$\x^*$ of the fixed multi-ray,
\[
 d_{\boldsymbol\omega}(\x^k,\x^*)
 \leq q^k d_{\boldsymbol\omega}(\x^0,\x^*),\qquad k\geq1.
\]
Theorem~\ref{thm:ray} gives the rate $c$ itself. For several blocks, the
infimum over weights in Definition~\ref{def:block-he} need not be
attained, so the bound can fail at $q=c$.\footnote{For instance,
take two blocks of equal dimension and
$F(\x_1,\x_2)=(\x_2,\one)$. Its Lipschitz constant under
$d_{\boldsymbol\omega}$ is $\omega_2/\omega_1$.
Thus $c=0$, yet the bound fails at $k=1$ for $q=0$:
if $\x_2^0\not\sim\one$, then $\x_1^1=\x_2^0\not\sim\one$,
whereas the fixed multi-ray is $([\one],[\one])$.}

A fixed multi-ray determines the ratios within each block.
To recover a fixed point, we must also find block scales that make
all multipliers equal to one. For a multi-homogeneous map with
matrix $H$, write
$\operatorname{range}(I-H)=\{(I-H)\mathbf u:\mathbf u\in\R^s\}$
for the column space of $I-H$ and
$\ker(I-H)=\{\mathbf v\in\R^s:(I-H)\mathbf v=\mathbf0\}$
for its kernel.

\begin{corollary}\label{cor:multiraypoint}
Suppose $F$ is multi-homogeneous with matrix $H$ and
$c=\overline{\HE}^{\mathrm{blk}}_F<1$.
Choose any representative $\x^*$ of the fixed multi-ray and write
$F_i(\x^*)=\lambda_i\x_i^*$ and
$\boldsymbol\lambda=(\lambda_1,\ldots,\lambda_s)^\top$.
\begin{enumerate}[label=\textup{(\roman*)},leftmargin=*,nosep]
\item If $I-H$ is singular, then $F$ has a fixed point, unique up to
blockwise scale, if and only if
$\ln\boldsymbol\lambda\in\operatorname{range}(I-H)$.

Suppose $F$ has a fixed point and is locally Lipschitz continuous.
Every fixed point is Lyapunov stable if and only if $(H^k)$ is bounded.
The fixed points are attractive if and only if $(H^k)$ converges.
If $(H^k)$ converges, then from every $\x^0\in\mathcal X$ the
iterates converge geometrically to a fixed point.

\item If $I-H$ is nonsingular, then $F$ has a unique fixed point $\y$ with
$\y_i=e^{\alpha_i}\x_i^*$, where
$\boldsymbol\alpha=(I-H)^{-1}\ln\boldsymbol\lambda$.
If $F$ is continuous, $\y$ is globally asymptotically stable
if and only if $\rhoo(H)<1$.
\end{enumerate}
\end{corollary}

\begin{proof}
See Appendix~\ref{app:fixed-multiray}.
\end{proof}

For a single block, $H=(r)$ and $I-H$ is singular if and only if
$r=1$. In part~(i), the condition for existence reduces to
$\lambda=1$ and $H^k=(1)$ for every $k$. In part~(ii),
$\rhoo(H)<1$ reduces to $|r|<1$, as in Corollary~\ref{cor:raypoint}.

Theorem~\ref{thm:multiray} requires no differentiability. To check
$\overline{\HE}^{\mathrm{blk}}_F<1$ for smooth maps, we bound the
response of each $F_i$ to a change in $\x_j$. This approach follows the
logic of Perov's fixed-point theorem \citep{perov1964cauchy} as used
by \citet{allen2024equilibrium}.

Fix $i,j$ and hold all blocks other than $j$ at $\x_{-j}$. The map
\[
 g_{\x_{-j}}(\z)
 =F_i(\x_1,\ldots,\x_{j-1},\z,\x_{j+1},\ldots,\x_s)
\]
preserves rays. Define the \emph{partial Hilbert elasticity} and
its global bound by
\[
 \HE^F_{ij}(\x)=\HE_{g_{\x_{-j}}}(\x_j),
 \qquad
 \overline{\HE}^F_{ij}=\sup_{\x\in\mathcal X}\HE^F_{ij}(\x).
\]
If $F$ is continuously differentiable, write $\E^{F_i}_{\x_j}(\x)$
for the elasticity matrix of $g_{\x_{-j}}$ at $\x_j$.
Proposition~\ref{prop:calculation} gives
\[
 \HE^F_{ij}(\x)=\delta\!\left(\E^{F_i}_{\x_j}(\x)\right),
 \qquad
 \bigl[\E^{F_i}_{\x_j}(\x)\bigr]_{k\ell}
 =\frac{\partial\ln (F_i(\x))_k}{\partial\ln(\x_j)_\ell}.
\]
The next result combines these bounds into a single test.

\begin{proposition}\label{prop:block-elasticity}
Let $F:\mathcal X\to\mathcal X$ be continuously differentiable and
block-ray-preserving. If $U=(u_{ij})\in\R_+^{s\times s}$ satisfies
$\overline{\HE}^F_{ij}\leq u_{ij}$ for all $i,j$, then
$\overline{\HE}^{\mathrm{blk}}_F\leq\rhoo(U)$.
\end{proposition}

\begin{proof}
See Appendix~\ref{app:block-bound}.
\end{proof}

\section{App III: Universal Gravity}
\label{sec:universal-gravity}

In this section, we apply the block Hilbert elasticity to the universal-gravity framework of \citet{AllenArkolakisTakahashi2020} (henceforth AAT) and address an open question raised by \citet{Allen25}.

Consider an economy with $n\geq 2$ countries indexed by $N=\{1,\ldots,n\}$. Let $p_i>0$ denote the price of the good produced in country $i$, $P_i>0$ the CES price index in country $i$, and $\p,\mathbf{P}\in\mathbb{R}_{++}^n$ the corresponding price vectors. Each country $i$ has an exogenous supply shifter $c_i>0$, and the scalars $\phi$ and $\psi$ denote AAT's country-invariant demand and supply gravity constants. Given finite bilateral trade costs $t_{ij}\in[1,\infty)$, define the bilateral trade kernel $K\in\mathbb{R}_{++}^{n\times n}$ by $K_{ij}=t_{ij}^{-\phi}$.\footnote{We write $t_{ij}$ rather than AAT's $\tau_{ij}$ to distinguish bilateral trade costs from the Birkhoff contraction coefficient $\tau(K)$. Throughout this application we require $K\gg 0$, so all bilateral trade costs are finite and all goods are tradable across all country pairs; \citet{AllenArkolakisTakahashi2020} also allow zero entries.} Throughout, we maintain balanced trade together with $K\gg 0$, $\phi\neq 0$, and $1+\phi+\psi\neq 0$. A positive equilibrium price pair $(\p,\mathbf{P})$ satisfies 
\begin{align}
 c_i p_i^{1+\phi}\left(\frac{p_i}{P_i}\right)^\psi
 &=\sum_{j\in N} K_{ij} c_j P_j^\phi p_j\left(\frac{p_j}{P_j}\right)^\psi,
  \label{eq:aat1}\\
 P_i^{-\phi}
 &=\sum_{j\in N} K_{ji} p_j^{-\phi}. \label{eq:aat2}
\end{align}

Introducing the transformed variables $x_i:=p_i^{1+\phi+\psi}P_i^{-\psi}$ and $y_i:=P_i^{-\phi}$ for $i\in N$, the system \eqref{eq:aat1}--\eqref{eq:aat2} takes the two-block power form
\begin{align}
 x_i &= \sum_{j\in N} K_{ij} c_i^{-1} c_j x_j^{a_{11}} y_j^{a_{12}},
 \label{eq:gravity-x}\\
 y_i &= \sum_{j\in N} K_{ji} x_j^{a_{21}} y_j^{a_{22}}, \label{eq:gravity-y}
\end{align}
where the exponent matrix $A=(a_{k\ell})_{k,\ell=1}^2$ is given by
\begin{equation}
 A=\frac{1}{1+\phi+\psi}
 \begin{pmatrix}
  1+\psi & -(1+\phi)\\
  -\phi & \psi
 \end{pmatrix}.
 \label{eq:A-matrix}
\end{equation}
Let $|A|$ denote the entrywise absolute value of $A$ and $\rhoo(|A|)$ its spectral radius. AAT show that a positive equilibrium solving \eqref{eq:aat1}--\eqref{eq:aat2} exists and is unique up to scale whenever $\rhoo(|A|)\leq 1$.\footnote{In fact, \(\rho(|A|)\geq 1\) always holds. Theorem~1(iii) of \citet{AllenArkolakisTakahashi2020} establishes existence and uniqueness up to scale in two parameter regions: either $\phi>0$ and $\psi\geq 0$, or $\phi\leq -1$ and $\psi\leq -1$. Both regions satisfy $\rhoo(|A|)=1$. The equality $\rhoo(|A|)=1$ also holds when $\phi=-1$ and $-1<\psi\leq -1/2$. See Appendix~\ref{app:universal-gravity} for the full characterization.} However, as \citet[Section~6.5]{Allen25} observes,
\begin{quote}
 given a particular geography, the equilibrium may still be unique even if $\rho(|\mathbf{A}|)>1$. It remains an outstanding question how in these cases the particular geography interacts with the model elasticities to determine the number of possible equilibria.
\end{quote}

To examine how geography restores uniqueness when AAT's elasticity condition fails, we cast \eqref{eq:gravity-x}--\eqref{eq:gravity-y} as a fixed-point problem. Let $F:\mathbb{R}_{++}^n\times\mathbb{R}_{++}^n\to\mathbb{R}_{++}^n\times\mathbb{R}_{++}^n$ denote the operator defined by the right-hand sides of \eqref{eq:gravity-x}--\eqref{eq:gravity-y}. Because $\phi\neq 0$ and $1+\phi+\psi\neq 0$, the change of variables $(\p,\mathbf{P})\mapsto(\x,\y)$ is a bijection on $\mathbb{R}_{++}^n\times\mathbb{R}_{++}^n$; hence $(\p,\mathbf{P})$ solves \eqref{eq:aat1}--\eqref{eq:aat2} if and only if $F(\x,\y)=(\x,\y)$. Moreover, scaling prices by any $t>0$, $(\p,\mathbf{P})\mapsto(t\p,t\mathbf{P})$, rescales the two blocks to $(t^{1+\phi}\x,t^{-\phi}\y)$.

\begin{proposition}\label{prop:aat}
The global block Hilbert elasticity of $F$ satisfies $\overline{\HE}^{\mathrm{blk}}_F\leq\tau(K)\rhoo(|A|)$. Consequently, if
\begin{equation}
 \tau(K)\rhoo(|A|)<1,
 \label{eq:gravity-condition}
\end{equation}
then the system \eqref{eq:aat1}--\eqref{eq:aat2} admits a unique positive
solution up to scale.

Under \eqref{eq:gravity-condition}, every fixed point of $F$ is
Lyapunov stable if and only if $\phi\ne-1/2$ and
$(1+2\phi)(1+2\psi)\geq0$. The fixed points are attractive
if and only if $(1+2\phi)(1+2\psi)>0$. The iterates then converge
geometrically.
\end{proposition}

\begin{proof}
See Appendix~\ref{app:universal-gravity}.
\end{proof}

Under \eqref{eq:gravity-condition}, $\psi=-1/2$ is the only case of
Lyapunov stability without attractivity. Both rows of $A$ then
sum to $-1$. Thus, for any fixed point
$(\x^*,\y^*)$ and any $t>0$ with $t\ne1$, the iterates starting at
$(t\x^*,t\y^*)$ alternate between $(t\x^*,t\y^*)$ and
$(t^{-1}\x^*,t^{-1}\y^*)$.

Since $\tau(K)<1$ for every strictly positive $K$,
Proposition~\ref{prop:aat} recovers AAT's uniqueness result
whenever $\rhoo(|A|)=1$. When $\rhoo(|A|)>1$, how much can relative
trade costs differ across origins while still guaranteeing uniqueness?

Let $\mathbf t=(t_{ij})$ denote the trade-cost matrix.
Recall the Hilbert cross-ratio $R(\mathbf t)$ defined in
Section~\ref{sec:global-elasticity}.
We have $R(\mathbf t)\geq1$, with equality if and only if
the rows of $\mathbf t$ are proportional.
The closer $R(\mathbf t)$ is to one, the less the relative
cost of serving any two destinations differs across origins.

\begin{corollary}\label{cor:trade-cost}
Suppose $\rhoo(|A|)>1$.
The equilibrium price system \eqref{eq:aat1}--\eqref{eq:aat2} admits a unique positive solution up to scale, if
\begin{equation}\label{eq:cost-bound}
 R(\mathbf t)
 <
 \left(
 \frac{\rhoo(|A|)+1}{\rhoo(|A|)-1}
 \right)^{2/|\phi|}.
\end{equation}
\end{corollary}

\begin{proof}
See Appendix~\ref{app:trade-cost}.
\end{proof}

Corollary~\ref{cor:trade-cost} separates geography from model
elasticities. The left-hand side of \eqref{eq:cost-bound} measures
the dispersion of relative trade costs across origins. 

Why do relative costs matter? In \eqref{eq:aat1}, raise the demand
term $c_jP_j^\phi p_j(p_j/P_j)^\psi$ for destination $j$ by $1\%$,
holding the other destination terms fixed. For each origin $i$,
the sum on the right rises by $1\%$ times the initial share of
$i$'s sales going to $j$. If $R(\mathbf t)=1$, the relative weight
$K_{ij}/K_{i\ell}=(t_{ij}/t_{i\ell})^{-\phi}$ is the same for all
origins. Each origin then sells the same fraction of its output
in $j$, so all the sums rise by the same proportion.

\section{Conclusion}

In this paper, we have introduced the Hilbert elasticity as a  generalization of the Hicks elasticity of substitution, and demonstrated that self-mappings on the strictly positive space with Hilbert elasticity below one admits a unique fixed-ray. As applications, we have  proved new results in CES exchange economy and addressed an open problem in  the  universal gravity model. In the future, we shall explore more economic meanings of this method, especially the relationship between gross substitutability and Hilbert elasticity. We shall also also explore more applications of the Hilbert elasticity method, including the general exchange economy and more models in international trade and spatial economics.

\appendix
\section{Proofs of the Main Results}
\subsection{Point and Global Elasticities}
\label{app:th1pf}

\begin{proof}[Proof of Proposition~\ref{prop:calculation}]
Fix $\x\gg0$. By Lemma~\ref{lem:general-euler}, every elasticity
matrix $\E^F(\x)$ has equal row sums. Lemma~\ref{lem:row-difference}
therefore gives $\|\E^F(\x)\|_{\osc}=\delta(\E^F(\x))$.
We show that this norm is the point elasticity.
For the lower bound, take any $\mathbf h\in\R^n$ with
$\osc(\mathbf h)>0$ and put $\z(s)=\x\odot e^{s\mathbf h}$.
Since $\ln z_j(s)=\ln x_j+s h_j$, the chain rule gives
$\left.\frac{\D}{\D s}\ln F_i(\z(s))\right|_{s=0}
=\sum_j\E^F_{ij}(\x)h_j$. For $s>0$, $d_H(\z(s),\x)=s\osc(\mathbf h)$,
so
\[
 \HE_F(\z(s),\x)
 =\frac{\osc\!\left((\ln F(\z(s))-\ln F(\x))/s\right)}
        {\osc(\mathbf h)}.
\]
By continuity of $\osc$,
\[
 \lim_{s\downarrow0}\HE_F(\z(s),\x)
 =\frac{\osc(\E^F(\x)\mathbf h)}{\osc(\mathbf h)}.
\]
The pairs $(\z(s),\x)$ enter the limsup defining $\HE_F(\x)$, so
$\HE_F(\x)$ is at least this limit. Taking the supremum over such
$\mathbf h$ gives $\HE_F(\x)\geq\|\E^F(\x)\|_{\osc}$.

For the reverse inequality, take any $\y\not\sim\z$.
Join $\y$ to $\z$ by
$\boldsymbol\gamma(s)=\y^{1-s}\odot\z^s$, $0\leq s\leq1$, and
write $\mathbf h=\ln\z-\ln\y$. Along this path,
$\ln\boldsymbol\gamma(s)=\ln\y+s\mathbf h$, so the chain rule gives
$\frac{\D}{\D s}\ln F(\boldsymbol\gamma(s))
=\E^F(\boldsymbol\gamma(s))\mathbf h$.
Integrating and taking oscillations yields
\[
 \begin{aligned}
 d_H(F(\y),F(\z))
 &=\osc\!\left(\int_0^1\E^F(\boldsymbol\gamma(s))\mathbf h\,\D s\right)\\
 &\leq\int_0^1\osc\!\left(\E^F(\boldsymbol\gamma(s))\mathbf h\right)\,\D s\\
 &\leq\osc(\mathbf h)\sup_{0\leq s\leq1}\|\E^F(\boldsymbol\gamma(s))\|_{\osc}.
 \end{aligned}
\]
The first inequality follows from convexity of $\osc$ and the second
from the induced norm. Dividing by $\osc(\mathbf h)=d_H(\y,\z)>0$
gives
\begin{equation}\label{eq:he-path}
 \HE_F(\y,\z)\leq
 \sup_{0\leq s\leq1}\|\E^F(\boldsymbol\gamma(s))\|_{\osc}.
\end{equation}

Now let $\y$ and $\z$ approach $\x$ in Hilbert distance. Rescale
each endpoint to have last coordinate $x_n$. Ray preservation leaves
the arc elasticity unchanged, so we may apply \eqref{eq:he-path} to
the rescaled pair. Since the last entry of $\ln\y-\ln\x$ is zero,
\[
 \|\ln\y-\ln\x\|_\infty\leq\osc(\ln\y-\ln\x)=d_H(\y,\x),
\]
and similarly for $\z$. Thus the entire log segment converges
uniformly to $\ln\x$. By continuity of $\E^F$ and the finite
row-difference formula \eqref{eq:dobrushin}, the supremum along
this segment converges to $\|\E^F(\x)\|_{\osc}$. Taking the
two-point limit superior proves the reverse inequality.

Finally, \eqref{eq:he-path} holds for every $\y\not\sim\z$, and
the supremum along the path is no larger than the supremum over
all $\x\gg0$. Taking the supremum over pairs therefore gives
\[
 \overline{\HE}_F
 \leq\sup_{\x\gg0}\|\E^F(\x)\|_{\osc}
 =\sup_{\x\gg0}\HE_F(\x).
\]
Conversely, the limsup defining each $\HE_F(\x)$ is bounded by
$\overline{\HE}_F$, the supremum over all nonproportional pairs.
This proves the global formula.
\end{proof}

\subsection{Fixed Rays and Fixed Points}
\label{app:ray-proof}

\begin{proof}[Proof of Theorem~\ref{thm:ray}]
Let $\Sigma=\{\x\in\R_{++}^n:x_n=1\}$.
Each ray $[\x]$ has a unique representative $\x/x_n$ in $\Sigma$.
By Lemma~\ref{lem:hilbert-log-quotient} in the Online Appendix,
$(\Sigma,d_H)$ is a complete metric space.

Even if $\mathbf a\in\Sigma$, the last coordinate of $F(\mathbf a)$
need not be one. We therefore define $\widehat F:\Sigma\to\Sigma$ by
$\widehat F(\mathbf a)=F(\mathbf a)/F_n(\mathbf a)$.
For any $\mathbf a,\mathbf b\in\Sigma$, $ d_H(\widehat F(\mathbf a),\widehat F(\mathbf b))
 =d_H(F(\mathbf a),F(\mathbf b))\leq c\,d_H(\mathbf a,\mathbf b).$
Banach's fixed-point theorem gives a unique fixed point
$\mathbf a^*$ of $\widehat F$ in $\Sigma$.

The equality $\widehat F(\mathbf a^*)=\mathbf a^*$ implies
$F(\mathbf a^*)=F_n(\mathbf a^*)\mathbf a^*$. Since $F$ preserves
rays, $[\mathbf a^*]$ is a fixed ray of $F$.
To prove uniqueness, let $\mathbf b\in\Sigma$ represent any fixed ray of $F$.
Then $F(\mathbf b)=\lambda\mathbf b$ for some $\lambda>0$.
Since $b_n=1$, we have $F_n(\mathbf b)=\lambda$ and hence
$\widehat F(\mathbf b)=\mathbf b$. Uniqueness of the fixed point of
$\widehat F$ gives $\mathbf b=\mathbf a^*$, so the fixed ray is unique.

Finally, let $\x^*$ be any representative of this ray.
Since $F^k(\x^*)\sim\x^*$, applying the bound for $F$ repeatedly gives
\begin{equation}\label{eq:ray-rate}
 d_H(\x^k,\x^*)=d_H(F^k(\x^0),F^k(\x^*))
 \leq c^k d_H(\x^0,\x^*),\quad k\geq0.
\end{equation}
\end{proof}

\begin{proof}[Proof of Corollary~\ref{cor:raypoint}]
By Theorem~\ref{thm:ray}, every fixed point of $F$ lies on
$[\x^*]$. Since $F(t\x^*)=t^r\lambda\x^*$ for every $t>0$,
the vector $t\x^*$ is a fixed point if and only if
$t^{1-r}=\lambda$.

\medskip
\noindent\emph{(i) $r=1$.}
If $\lambda=1$, every vector on $[\x^*]$ is a fixed point.
If $\lambda\ne1$, there is no fixed point.

Suppose $\lambda=1$ and $F$ is locally Lipschitz continuous.
Let $\y$ be any fixed point of $F$.
Recall that
$d_H(\x^k,\y)=\max_{j,\ell}
|\ln(x_j^k/x_\ell^k)-\ln(y_j/y_\ell)|$.
Fix $i$. Restricting the maximum to pairs $(j,i)$
and applying \eqref{eq:ray-rate} gives
 \begin{equation}\label{eq:bound}
 \|\ln(\x^k/x_i^k)-\ln(\y/y_i)\|_\infty
 =\max_j\left|\ln\frac{x_j^k}{x_i^k}
             -\ln\frac{y_j}{y_i}\right|
 \leq d_H(\x^k,\y)
 \leq c^k d_H(\x^0,\y).
\end{equation}

We derive the following recursion for a general degree $r$ so that it also
applies in part~(ii). By homogeneity,
$x_i^{k+1}=(x_i^k)^r F_i(\x^k/x_i^k)$
and $y_i=y_i^r F_i(\y/y_i)$.
Dividing the two equalities and taking logarithms gives
\begin{equation}\label{eq:recursion}
 \ln\frac{x_i^{k+1}}{y_i}
 =r\ln\frac{x_i^k}{y_i}+b_i^k,\quad
 b_i^k=\ln\frac{F_i(\x^k/x_i^k)}{F_i(\y/y_i)}.
\end{equation}

Since $F$ is locally Lipschitz continuous and the exponential
and logarithm are continuously differentiable, the map
$\uu\mapsto\ln F_i(e^\uu)$ is Lipschitz with some constant
$L_i$ on a neighborhood of $\ln(\y/y_i)$.
By \eqref{eq:bound},
$\ln(\x^k/x_i^k)\to\ln(\y/y_i)$ as $k\to\infty$.
Hence, for all sufficiently large $k$,
$\ln(\x^k/x_i^k)$ lies in this neighborhood, and
\[
 |b_i^k|
 =\left|\ln F_i(\x^k/x_i^k)-\ln F_i(\y/y_i)\right|
 \leq L_i\|\ln(\x^k/x_i^k)-\ln(\y/y_i)\|_\infty
 \leq L_i c^k d_H(\x^0,\y).
\]
Since $n$ is finite, taking $L=\max_i L_i$ gives
$\max_i|b_i^k|\leq Lc^k d_H(\x^0,\y)$
for all sufficiently large $k$.

Setting $r=1$ in \eqref{eq:recursion} gives
$\ln(x_i^{k+1}/x_i^k)=b_i^k$. For any such $k$ and every $m>k$, summing gives $\|\ln\x^m-\ln\x^k\|_\infty
\leq\sum_{\ell=k}^{m-1}\max_i|b_i^\ell|
\leq Lc^k d_H(\x^0,\y)/(1-c).$
Thus $(\ln\x^k)$ is Cauchy in $\R^n$ and converges to
$\ln\x^\infty$ for some $\x^\infty\gg0$.
Letting $m\to\infty$ in the preceding inequality and using
local Lipschitz continuity of the exponential function gives
$\x^k\to\x^\infty$ at a geometric rate of at most~$c$.
By continuity of $F$, $\x^\infty$ is a fixed point.

Next, we prove Lyapunov stability of $\y$.
Fix $\varepsilon>0$ and choose $\eta>0$ such that
$\|\ln\x-\ln\y\|_\infty<\eta$ implies
$\|\x-\y\|_\infty<\varepsilon$.
If $\x^0$ is sufficiently close to $\y$, the bound on the
log ratios ensures that the estimate on $|b_i^k|$ holds
for every $k\geq0$.
Summing from the initial step and applying the triangle
inequality gives
$\|\ln\x^k-\ln\y\|_\infty
\leq\|\ln\x^0-\ln\y\|_\infty
+Ld_H(\x^0,\y)/(1-c)$.
The right-hand side is independent of $k$ and tends to zero
as $\x^0\to\y$.
We can therefore choose $\delta>0$ such that
$\|\x^0-\y\|_\infty<\delta$ makes this bound smaller than
$\eta$, and hence $\|\x^k-\y\|_\infty<\varepsilon$
for every $k\geq0$.

\medskip
\noindent\emph{(ii) $r\ne1$.}
The equation $t^{1-r}=\lambda$ has a unique positive solution.
Hence $\y=\lambda^{1/(1-r)}\x^*$ is the unique fixed point of $F$.

To see why $|r|<1$ is necessary for global asymptotic
stability, take $\x^0=t\y$ with $t>1$.
Homogeneity gives $\x^k=t^{r^k}\y$.
Convergence to $\y$ requires $r^k\to0$, so $|r|<1$.

For sufficiency, suppose $|r|<1$ and $F$ is continuous. As in part~(i), \eqref{eq:bound} gives
$\ln(\x^k/x_i^k)\to\ln(\y/y_i)$ for every $i$.
Since $\uu\mapsto\ln F_i(e^\uu)$ is continuous, $|b_i^k|
 =\left|\ln F_i(\x^k/x_i^k)-\ln F_i(\y/y_i)\right|
 \rightarrow 0$ hence $\max_i|b_i^k|\to0$.
 
Given $\eta>0$, choose $k_0$ such that
$\max_i|b_i^k|\leq(1-|r|)\eta$ for every $k\geq k_0$.
For every $i$ and $k>k_0$, iterating \eqref{eq:recursion}
from $k_0$ to $k-1$ gives
$\ln(x_i^k/y_i)
=r^{k-k_0}\ln(x_i^{k_0}/y_i)
+\sum_{\ell=k_0}^{k-1}r^{k-1-\ell}b_i^\ell$.
By the choice of $k_0$ and the triangle inequality,
$\left|\sum_{\ell=k_0}^{k-1}r^{k-1-\ell}b_i^\ell\right|
\leq(1-|r|)\eta\sum_{\ell=0}^{k-k_0-1}|r|^\ell
=\eta(1-|r|^{k-k_0})\leq\eta$.
Taking absolute values and then the maximum over $i$ gives
\[
 \|\ln\x^k-\ln\y\|_\infty
 \leq |r|^{k-k_0}\|\ln\x^{k_0}-\ln\y\|_\infty
      +\eta,\qquad k>k_0.
\]
Letting $k\to\infty$ and then $\eta\downarrow0$ gives
$\x^k\to\y$.

It remains to prove Lyapunov stability.
Fix $\varepsilon>0$ and choose $\eta>0$ as in part~(i).
By continuity of $F$ and the uniform bound on the log ratios,
we can choose $\delta>0$ such that
$\|\x^0-\y\|_\infty<\delta$ implies both
$\|\ln\x^0-\ln\y\|_\infty<\eta$ and
$\max_i|b_i^k|<(1-|r|)\eta$ for every $k\geq0$.
The recursion then gives
$\|\ln\x^{k+1}-\ln\y\|_\infty<|r|\eta+(1-|r|)\eta=\eta$
whenever $\|\ln\x^k-\ln\y\|_\infty<\eta$.
By induction, $\|\x^k-\y\|_\infty<\varepsilon$
for every $k\geq0$.
\end{proof}

\subsection{Fixed Multi-Rays and Fixed Points}
\label{app:fixed-multiray}

\begin{proof}[Proof of Theorem~\ref{thm:multiray}]
Fix $q\in(c,1)$. By
Definition~\ref{def:block-he}, some $\boldsymbol\omega\gg0$ satisfies
\[
 d_{\boldsymbol\omega}(F(\x),F(\y))
 \leq q\,d_{\boldsymbol\omega}(\x,\y)
 \qquad\text{for all }\x,\y\in\mathcal X.
\]
For pairs at zero distance the inequality follows from block-ray
preservation.

Let $\Sigma_i=\{\mathbf u\in\R_{++}^{n_i}:u_{n_i}=1\}$ and
$\boldsymbol\Sigma=\prod_{i=1}^s\Sigma_i$.
Define $N:\mathcal X\to\boldsymbol\Sigma$ by
$N(\x)=(\x_i/(\x_i)_{n_i})_{i=1}^s$
and let $\widehat F=N\circ F$ on $\boldsymbol\Sigma$.

To prove completeness, let $(\z^k)$ be a Cauchy sequence in
$(\boldsymbol\Sigma,d_{\boldsymbol\omega})$. For each $i$, the bound
$d_H(\z_i^k,\z_i^m)\leq\omega_i d_{\boldsymbol\omega}(\z^k,\z^m)$
implies that $(\z_i^k)$ is Cauchy under $d_H$.
By Lemma~\ref{lem:hilbert-log-quotient} in the Online Appendix,
each $(\Sigma_i,d_H)$ is complete, so $(\z_i^k)$ converges to some
$\z_i\in\Sigma_i$.
Since there are finitely many blocks, $\z=(\z_1,\ldots,\z_s)\in\boldsymbol\Sigma$
satisfies $d_{\boldsymbol\omega}(\z^k,\z)=\max_i d_H(\z_i^k,\z_i)/\omega_i\to0$.

Since $N$ preserves each block's Hilbert distance, $\widehat F$ is
a contraction on $\boldsymbol\Sigma$. Banach's fixed-point theorem
gives a unique fixed point $\mathbf a^*$ of $\widehat F$ in
$\boldsymbol\Sigma$. $\widehat F(\mathbf a^*)=\mathbf a^*$ implies $F_i(\mathbf a^*)=(F_i(\mathbf a^*))_{n_i}\mathbf a_i^*,\forall i=1,\ldots,s.$ By block-ray preservation, $([\mathbf a_1^*],\ldots,[\mathbf a_s^*])$
is a fixed multi-ray of $F$.

To prove uniqueness, let $\mathbf b\in\boldsymbol\Sigma$
represent any fixed multi-ray of $F$.
Then $F_i(\mathbf b)=\lambda_i\mathbf b_i$ for some
$\lambda_i>0$ in each block.
Since $(\mathbf b_i)_{n_i}=1$, we have
$(F_i(\mathbf b))_{n_i}=\lambda_i$ for every $i$.
Hence $\widehat F(\mathbf b)=\mathbf b$.
Uniqueness of the fixed point of $\widehat F$ gives
$\mathbf b=\mathbf a^*$, so the fixed multi-ray is unique.

For any representative $\x^*$ of the unique fixed multi-ray,
$F^k(\x^*)$ represents the same multi-ray for every $k\geq1$.
Iterating the bound gives $ d_{\boldsymbol\omega}(\x^k,\x^*)
 =d_{\boldsymbol\omega}(F^k(\x^0),F^k(\x^*))
 \leq q^k d_{\boldsymbol\omega}(\x^0,\x^*).$

In block $i$, 
$d_H(\x_i^k,\x_i^*)\leq\omega_i q^k d_{\boldsymbol\omega}(\x^0,\x^*)$.
Since each log ratio remains in a bounded interval on which
the exponential function is Lipschitz, the coordinate ratios
within each block converge at a geometric rate of at most~$q$.
\end{proof}

\begin{proof}[Proof of Corollary~\ref{cor:multiraypoint}]
By Theorem~\ref{thm:multiray}, every fixed point of $F$ represents
the unique fixed multi-ray and hence has the form
$(t_1\x_1^*,\ldots,t_s\x_s^*)$ with $t_i>0$ for every $i$.
By \eqref{eq:homomatrix} and $F_i(\x^*)=\lambda_i\x_i^*$, the vector
$(t_1\x_1^*,\ldots,t_s\x_s^*)$ is a fixed point if and only if
$\lambda_i\prod_j t_j^{h_{ij}}=t_i$ for every $i$.
Writing $t_i=e^{\alpha_i}$ and taking logarithms gives
$(I-H)\boldsymbol\alpha=\ln\boldsymbol\lambda$.

\medskip
\noindent\emph{(i) $I-H$ is singular.}
By the definition of the column space, $F$ has a fixed point
if and only if $\ln\boldsymbol\lambda\in\operatorname{range}(I-H)$.
Suppose this condition holds. Let $\y$ be any fixed point and
$\boldsymbol\alpha_0$ the corresponding solution. All solutions are $\boldsymbol\alpha_0+\mathbf v$
with $\mathbf v\in\ker(I-H)$. Hence the fixed points of $F$ are
$(e^{v_1}\y_1,\ldots,e^{v_s}\y_s)$ 
for all
$\mathbf{v}\in \ker(I-H)$.

We next derive necessary conditions for Lyapunov stability and
attractivity. For this purpose, it suffices to consider initial
vectors on the fixed multi-ray. For any $\mathbf w\in\R^s$, repeated application of
\eqref{eq:homomatrix} gives
\begin{equation}\label{eq:scale-powers}
 \x_i^0=e^{w_i}\y_i\ \text{for all }i
 \quad\Longrightarrow\quad
 \x_i^k=e^{(H^k\mathbf w)_i}\y_i\ \text{for all }i,\ k\geq0.
\end{equation}
Suppose $\y$ is Lyapunov stable. For
$\varepsilon=\frac12\min_{i,\ell}(\y_i)_\ell>0$,
there exists $\delta>0$ such that
$\|\x^0-\y\|_\infty<\delta$ implies
$\|\x^k-\y\|_\infty<\varepsilon$ for every $k\geq0$.
Choose $a>0$ such that $(e^a-1)\|\y\|_\infty<\delta$.
For each $j$, take $\mathbf w=a\mathbf e_j$ in
\eqref{eq:scale-powers}, where $\mathbf e_j$ is the $j$th
standard basis vector of $\R^s$. Then
$\|\x^0-\y\|_\infty<\delta$, so by the choice of $\varepsilon$,
$\frac12\y_i<\x_i^k=e^{a(H^k)_{ij}}\y_i<2\y_i$
for every $i$ and $k\geq0$.
Hence $|(H^k)_{ij}|\leq(\ln 2)/a$ for every $i,j$ and $k\geq0$,
so $(H^k)$ is bounded.

Suppose the fixed points are attractive. Fix $j$ and take
$\mathbf w=\mathbf e_j$ in \eqref{eq:scale-powers}.
Then $\x_i^k=e^{(H^k)_{ij}}\y_i$ for every $i$.
By attractivity, $\x^k$ converges to some fixed point $\x^\infty\gg0$.
Comparing the last coordinates of $\x_i^k$ and $\y_i$ gives
$(H^k)_{ij}=\ln((\x_i^k)_{n_i}/(\y_i)_{n_i})
\to\ln((\x_i^\infty)_{n_i}/(\y_i)_{n_i})$
for every $i$. Since $j$ is arbitrary, $(H^k)$ converges.

For sufficiency, suppose $F$ is locally Lipschitz continuous.

Take any $\x^0\in\mathcal X$.
Recall that $(N(\x))_i=\x_i/(\x_i)_{n_i}$. Fix $q\in(c,1)$ and choose
$\boldsymbol\omega$ as in the proof of Theorem~\ref{thm:multiray}.
We may take $\max_i\omega_i=1$, since multiplying all weights by
the same constant rescales both sides of the contraction inequality
equally. As in \eqref{eq:bound}, restricting the comparison in each
block to ratios with its last coordinate gives
\begin{equation}\label{eq:block-ratios}
 \|\ln N(\x^k)-\ln N(\y)\|_\infty
 \leq \max_i d_H(\x_i^k,\y_i)
 \leq q^k d_{\boldsymbol\omega}(\x^0,\y).
\end{equation}

It remains to study the last coordinate of each block. For
$i=1,\ldots,s$, let $a_i^k=\ln((\x_i^k)_{n_i}/(\y_i)_{n_i})$.
Since $\x_i^k=(\x_i^k)_{n_i}(N(\x^k))_i$, we have
$\ln\x_i^k-\ln\y_i
=a_i^k\one+\ln(N(\x^k))_i-\ln(N(\y))_i$.
Thus \eqref{eq:block-ratios} gives
$\|\ln\x^k-\ln\y\|_\infty\leq
\|\mathbf a^k\|_\infty+q^k d_{\boldsymbol\omega}(\x^0,\y)$.

We derive the analogue of \eqref{eq:recursion} for any $H$ so
that it also applies in part~(ii). By multi-homogeneity,
$\x_i^{k+1}=F_i(\x^k)
=\bigl(\prod_{j=1}^s(\x_j^k)_{n_j}^{h_{ij}}\bigr)F_i(N(\x^k))$.
Since $\y$ is a fixed point, the same identity holds with both
$\x^{k+1}$ and $\x^k$ replaced by $\y$.
Dividing the last coordinate of $\x_i^{k+1}$ by that of $\y_i$
and taking logarithms gives
$a_i^{k+1}=\sum_{j=1}^s h_{ij}a_j^k+b_i^k$.
In vector form,
\begin{equation}\label{eq:block-scales}
 \mathbf a^{k+1}=H\mathbf a^k+\mathbf b^k,\qquad
 b_i^k=\ln\frac{(F_i(N(\x^k)))_{n_i}}{(F_i(N(\y)))_{n_i}}.
\end{equation}

Since $F$ is locally Lipschitz continuous, so is each map
$\uu\mapsto\ln((F_i(e^\uu))_{n_i})$.
As there are finitely many blocks, these maps have a common
Lipschitz constant $L$ on a neighborhood of $\ln N(\y)$.
By \eqref{eq:block-ratios}, $\ln N(\x^k)$ lies in this neighborhood
for all sufficiently large $k$. Hence
$\|\mathbf b^k\|_\infty=\max_i|b_i^k|
\leq L\|\ln N(\x^k)-\ln N(\y)\|_\infty
\leq Lq^k d_{\boldsymbol\omega}(\x^0,\y)$.

To prove Lyapunov stability of $\y$, suppose
$M:=\sup_{k\geq0}\|H^k\|_\infty<\infty$.
Fix $\varepsilon>0$ and choose $\eta>0$ such that
$\|\ln\x-\ln\y\|_\infty<\eta$ implies
$\|\x-\y\|_\infty<\varepsilon$.
If $\x^0$ is sufficiently close to $\y$, \eqref{eq:block-ratios}
keeps $\ln N(\x^k)$ in the same neighborhood for every $k\geq0$.
Iterating \eqref{eq:block-scales} gives
$\mathbf a^k=H^k\mathbf a^0+\sum_{\ell=0}^{k-1}H^\ell\mathbf b^{k-1-\ell}$.
Since $\|H^\ell\|_\infty\leq M$ for every $\ell$,
\[
 \|\mathbf a^k\|_\infty
 \leq M\|\mathbf a^0\|_\infty+M\sum_{\ell=0}^{k-1}\|\mathbf b^\ell\|_\infty
 \leq M\|\mathbf a^0\|_\infty
     +\frac{ML}{1-q}d_{\boldsymbol\omega}(\x^0,\y).
\]
By \eqref{eq:block-ratios},
$\|\ln\x^k-\ln\y\|_\infty
\leq M\|\mathbf a^0\|_\infty+(1+ML/(1-q))d_{\boldsymbol\omega}(\x^0,\y)$.
The right-hand side tends to zero as $\x^0\to\y$ and is independent
of $k$. We can therefore choose $\delta>0$ such that
$\|\x^0-\y\|_\infty<\delta$ makes it smaller than $\eta$, and hence
$\|\x^k-\y\|_\infty<\varepsilon$ for every $k\geq0$.

Finally, suppose $H^k\to P$. To prove attractivity, we show that
from every $\x^0\in\mathcal X$ the iterates converge geometrically
to a fixed point, which need not be $\y$.
By \eqref{eq:block-ratios}, it remains
to control the last coordinate of each block. As in the proof
of Corollary~\ref{cor:raypoint}(i), we bound
$\|\mathbf a^{k+1}-\mathbf a^k\|_\infty$ by a geometric sequence.

Taking limits in $H^{k+1}=HH^k=H^kH$ and $H^{2k}=(H^k)^2$
gives $HP=PH=P^2=P$. Hence $(H-P)^k=H^k-P\to0$ for $k\geq1$,
so $\rhoo(H-P)<1$.
Since \eqref{eq:block-ratios} holds for any $q\in(c,1)$ with
suitable weights, take $\max\{c,\rhoo(H-P)\}<q<1$ and
$\rhoo(H-P)<\theta<q$. By the spectral radius formula,
$\|H^{\ell+1}-H^\ell\|_\infty=\|(H-I)(H-P)^\ell\|_\infty\leq D\theta^\ell$
for some $D>0$ and every $\ell\geq0$.
For the given $\x^0$, choose $C\geq Ld_{\boldsymbol\omega}(\x^0,\y)$
large enough that $\|\mathbf b^\ell\|_\infty\leq Cq^\ell$ also holds
for the finitely many initial terms.

Substituting $\mathbf a^k=H^k\mathbf a^0+
\sum_{\ell=0}^{k-1}H^\ell\mathbf b^{k-1-\ell}$ into
$\mathbf a^{k+1}-\mathbf a^k=(H-I)\mathbf a^k+\mathbf b^k$ gives
\[
 \begin{aligned}
 \|\mathbf a^{k+1}-\mathbf a^k\|_\infty
 &\leq D\theta^k\|\mathbf a^0\|_\infty
       +D\sum_{\ell=0}^{k-1}\theta^\ell\|\mathbf b^{k-1-\ell}\|_\infty
       +\|\mathbf b^k\|_\infty\\
 &\leq D\theta^k\|\mathbf a^0\|_\infty
       +DCq^{k-1}\sum_{\ell=0}^{k-1}(\theta/q)^\ell+Cq^k
 \leq C' q^k
 \end{aligned}
\]
for some $C'>0$, since $\theta/q<1$.
For $m>k$, summing gives
$\|\mathbf a^m-\mathbf a^k\|_\infty\leq C' q^k/(1-q)$.
Thus $(\mathbf a^k)$ is Cauchy in $\R^s$ and has a limit $\mathbf v$.
Letting $m\to\infty$ gives
$\|\mathbf a^k-\mathbf v\|_\infty\leq C' q^k/(1-q)$.
By \eqref{eq:block-ratios} and local Lipschitz continuity of the
exponential function, $\x_i^k=e^{a_i^k}(\y_i)_{n_i}(N(\x^k))_i$
converges geometrically to $e^{v_i}(\y_i)_{n_i}(N(\y))_i=e^{v_i}\y_i$.
Since $\mathbf b^k\to\mathbf0$, taking limits in
\eqref{eq:block-scales} gives $H\mathbf v=\mathbf v$.
Thus $\mathbf v\in\ker(I-H)$, so the limit
$(e^{v_1}\y_1,\ldots,e^{v_s}\y_s)$ is a fixed point of $F$.

\medskip
\noindent\emph{(ii) $I-H$ is nonsingular.}
The equation $(I-H)\boldsymbol\alpha=\ln\boldsymbol\lambda$ has
the unique solution $\boldsymbol\alpha=(I-H)^{-1}\ln\boldsymbol\lambda$.
Thus $F$ has a unique fixed point $\y$ with $\y_i=e^{\alpha_i}\x_i^*$.

If $\y$ is globally asymptotically stable, the
iterates in \eqref{eq:scale-powers} converge to $\y$ for every
$\mathbf w\in\R^s$. Thus $H^k\mathbf w\to\mathbf0$ for every
$\mathbf w$, so $H^k\to0$, or equivalently, $\rhoo(H)<1$.

For sufficiency, suppose $\rhoo(H)<1$ and $F$ is continuous.
As in part~(i), \eqref{eq:block-ratios} gives $N(\x^k)\to N(\y)$.
By continuity, $(F_i(N(\x^k)))_{n_i}\to(F_i(N(\y)))_{n_i}>0$
for every $i$. Thus \eqref{eq:block-scales} gives
$\|\mathbf b^k\|_\infty=\max_i|b_i^k|\to0$.
By the spectral radius formula,
$M:=\sum_{\ell=0}^\infty\|H^\ell\|_\infty<\infty$.
Given $\eta>0$, choose $k_0$ such that
$\|\mathbf b^\ell\|_\infty\leq\eta/M$ for every $\ell\geq k_0$.
For $k>k_0$, iterating \eqref{eq:block-scales} gives
$\mathbf a^k=H^{k-k_0}\mathbf a^{k_0}
+\sum_{\ell=k_0}^{k-1}H^{k-1-\ell}\mathbf b^\ell$.
By the choice of $k_0$ and the triangle inequality,
$\|\sum_{\ell=k_0}^{k-1}H^{k-1-\ell}\mathbf b^\ell\|_\infty
\leq(\eta/M)\sum_{\ell=0}^{k-k_0-1}\|H^\ell\|_\infty\leq\eta$.
Hence $\|\mathbf a^k\|_\infty
\leq\|H^{k-k_0}\|_\infty\|\mathbf a^{k_0}\|_\infty+\eta$.
Letting $k\to\infty$ and then $\eta\downarrow0$ gives
$\mathbf a^k\to\mathbf0$. Since $N(\x^k)\to N(\y)$,
we obtain $\x^k\to\y$.

It remains to prove Lyapunov stability.
Fix $\varepsilon>0$ and choose $\eta>0$ as in part~(i).
By \eqref{eq:block-ratios} and continuity of
$\x\mapsto\ln((F_i(\x))_{n_i})$ at $N(\y)$ for each $i$,
we can choose $\delta>0$ such that $\|\x^0-\y\|_\infty<\delta$
implies both $M\|\mathbf a^0\|_\infty+d_{\boldsymbol\omega}(\x^0,\y)<\eta/2$
and $\|\mathbf b^\ell\|_\infty<\eta/(2M)$ for every $\ell\geq0$.
Taking $k_0=0$ and summing as above gives $\|\ln\x^k-\ln\y\|_\infty
\leq M\|\mathbf a^0\|_\infty+\eta/2+d_{\boldsymbol\omega}(\x^0,\y)<\eta$.
Hence $\|\x^k-\y\|_\infty<\varepsilon$ for every $k\geq0$.
\end{proof}

\subsection{Block Elasticity Bounds}
\label{app:block-bound}

\begin{proof}[Proof of Proposition~\ref{prop:block-elasticity}]
Fix $i,j$. For every choice of $\x_{-j}$, the map $g_{\x_{-j}}$ is
continuously differentiable and ray-preserving. Since the supremum
defining $\overline{\HE}^F_{ij}$ ranges over all profiles,
Proposition~\ref{prop:calculation} gives
\[
 \overline{\HE}_{g_{\x_{-j}}}
 =\sup_{\z\gg0}\HE_{g_{\x_{-j}}}(\z)
 \leq\overline{\HE}^F_{ij}\leq u_{ij}.
\]
By Definition~\ref{def:he} and Section~\ref{sec:global-elasticity},
for all $\uu,\mathbf v\in\R_{++}^{n_j}$,
\begin{equation}\label{eq:oneblock}
 d_H\!\left(g_{\x_{-j}}(\uu),g_{\x_{-j}}(\mathbf v)\right)
 \leq u_{ij}d_H(\uu,\mathbf v).
\end{equation}
For proportional inputs both sides vanish. The same $u_{ij}$
therefore works regardless of the values of the other blocks.

For any $\x,\y\in\mathcal X$, replace one block at a time. Set $\z^{(0)}=\x$, and $\z^{(j)} =(\y_1,\ldots,\y_j,\x_{j+1},\ldots,\x_s),
 \forall j=1,\ldots,s.$

Since $\z^{(s)}=\y$, the triangle inequality and
\eqref{eq:oneblock} give
 $$d_H(F_i(\x),F_i(\y))
 \leq\sum_{j=1}^s
 d_H\!\left(F_i(\z^{(j-1)}),F_i(\z^{(j)})\right)
 \leq\sum_{j=1}^s u_{ij}d_H(\x_j,\y_j).$$

Now fix $\boldsymbol\omega\gg0$. Using
$d_H(\x_j,\y_j)\leq\omega_j d_{\boldsymbol\omega}(\x,\y)$,
dividing by $\omega_i$ and maximizing over $i$ gives
\[
 d_{\boldsymbol\omega}(F(\x),F(\y))
 \leq\left(\max_i\frac{(U\boldsymbol\omega)_i}{\omega_i}\right)
 d_{\boldsymbol\omega}(\x,\y).
\]
Recall from Definition~\ref{def:block-he} that we first take the
supremum of the distance ratios over all pairs and then the infimum over
all positive weights. Hence
\[
 \overline{\HE}^{\mathrm{blk}}_F
 \leq\inf_{\boldsymbol\omega\gg0}\max_i
       \frac{(U\boldsymbol\omega)_i}{\omega_i}
 =\rhoo(U),
\]
where the equality follows from the Collatz--Wielandt formula
\citep[p.~118]{LemmensNussbaum2012}.
\end{proof}

\section{Proofs in Applications}

\subsection{CES Exchange}
\label{app:ces}

\begin{lemma}\label{lem:ces-fixed}
A price vector $\p\gg0$ supports a competitive equilibrium if and only if
$F(\p)=\p$.
Moreover, for every $\p\gg0$,
\[
 \sum_i \frac{p_i\overline e_i}{\p^\top\overline{\mathbf e}}
         \left(\frac{F_i(\p)}{p_i}\right)^\sigma=1.
\]
\end{lemma}

\begin{proof}
By \eqref{eq:ces-map}, $F(\p)=\p$ if and only if all markets clear at $\p$.
Summing the binding budget constraints gives Walras' law,
$\sum_i p_i X_i(\p)=\p^\top\overline{\mathbf e}$.
Substituting $X_i(\p)=\overline e_i(F_i(\p)/p_i)^\sigma$
from \eqref{eq:ces-map} into Walras' law and dividing by
$\p^\top\overline{\mathbf e}$ yields the identity.
\end{proof}

\begin{proof}[Proof of Proposition~\ref{prop:GE}]
First suppose $F$ has a fixed ray and choose any representative
$\p^*$ of that ray. Write $F(\p^*)=\lambda\p^*$. Substituting
$F_i(\p^*)/p_i^*=\lambda$ into the budget identity in
Lemma~\ref{lem:ces-fixed} gives $\lambda^\sigma=1$ because the
weights sum to one. Hence $\lambda=1$.

Once we show $\overline{\HE}_F<1$, Theorem~\ref{thm:ray} gives a
unique fixed ray. Since $F$ is homogeneous of degree one and
$\lambda=1$, Corollary~\ref{cor:raypoint}(i) gives a fixed point
unique up to scale. By Lemma~\ref{lem:ces-fixed}, the fixed points
are the equilibrium prices. Since $F$ is continuously differentiable,
the same corollary gives Lyapunov stability and geometric convergence.
It remains to prove the bound on $\overline{\HE}_F$ and show that
\eqref{eq:GE} implies $c_{\mathrm{CES}}<1$.

Fix $\p\in\mathbb R_{++}^N$ and suppress price arguments.
Write $D_h=\sum_k\beta_{hk}p_k^{1-\sigma}$.
Let $S_{hi}$ and $V_{hi}$ denote good $i$'s shares in consumer $h$'s
expenditure and endowment value, respectively, and let $W_{ih}$ denote
consumer $h$'s share of aggregate demand for good $i$. Then
\begin{equation}\label{eq:share}
\begin{aligned}
 S_{hi}
 &=\frac{p_ix_{hi}}{w_h}
  =\frac{\beta_{hi}p_i^{1-\sigma}}{D_h},\\
 V_{hi}
 &=\frac{p_ie_{hi}}{w_h}
  =\frac{p_ie_{hi}}{\sum_k p_ke_{hk}},\\
 W_{ih}
 &=\frac{x_{hi}}{X_i}
  =\frac{\beta_{hi}(w_h/D_h)}{\sum_g\beta_{gi}(w_g/D_g)}.
\end{aligned}
\end{equation}
All three matrices are row-stochastic. The dimensions of $S$ and $V$
are $H\times N$, and those of $W$ are $N\times H$.
Differentiating $\ln x_{hi}=\ln w_h+\ln\beta_{hi}-\sigma\ln p_i-\ln D_h$
gives\footnote{See \citet[Section~9.1]{Varian1992} for the Slutsky
decomposition in an endowment economy and
\citet[p.~291]{SilberbergSuen2001} for the classical decomposition
in elasticity form.}
\[
 \frac{\partial\ln x_{hi}}{\partial\ln p_k}
 = V_{hk}-\sigma\mathbf1_{\{i=k\}}+(\sigma-1)S_{hk}.
\]
For $k\ne i$, the endowment income term $V_{hk}$ vanishes if and only if
$e_{hk}=0$. The fixed-income effect $(\sigma-1)S_{hk}$ has the sign
of $\sigma-1$. For instance, with two consumers, two goods, all
taste and endowment entries equal to one, unit prices and
$\sigma=1/2$, the cross-price elasticity is $1/2-1/4=1/4$.

Since $X_i=\sum_h x_{hi}$, its elasticity is the average of the
individual elasticities with weights $W_{ih}$. In particular,
$\E^X_{ik}=\sum_hW_{ih}\,\partial\ln x_{hi}/\partial\ln p_k$.
Differentiating $\ln F_i=\ln p_i+(\ln X_i-\ln\overline e_i)/\sigma$
in \eqref{eq:ces-map} then gives
\begin{equation}
 \begin{aligned}
 \E^X&=-\sigma I_N+WV+(\sigma-1)WS,\\
 \E^F&=I_N+\frac{\E^X}{\sigma}
       =\frac{WV+(\sigma-1)WS}{\sigma}.
 \end{aligned}
 \label{eq:ces-elasticity}
\end{equation}

Equation~\eqref{eq:share} identifies the three share matrices as
\[
 S=\E^B(\p^{1-\sigma}),\qquad
 V=\E^E(\p),\qquad
 W=\E^{B^\top}\bigl((w_h/D_h)_{h=1}^H\bigr).
\]
By Proposition~\ref{prop:calculation} and Lemma~\ref{lem:birkhopf},
their Doeblin contraction coefficients are bounded by the global Hilbert
elasticities of the corresponding linear maps. Thus
$\delta(S),\delta(W)\leq\tau(B)$ and $\delta(V)\leq\tau(E)$.
The matrix $E$ has no zero row or column, so any zero entry gives
$\tau(E)=1$.
Since $\E^F$ has row sums one, Proposition~\ref{prop:calculation}
and submultiplicativity of \(\osc\) (Lemma~\ref{lem:osc-operators}) give
\[
 \HE_F(\p)=\delta(\E^F(\p))
 \leq \frac{\delta(W)}{\sigma}
       \bigl[\delta(V)+|\sigma-1|\delta(S)\bigr]
 \leq c_{\mathrm{CES}}.
\]
Taking the supremum over $\p\gg0$ proves the global bound.

Write $c=c_{\mathrm{CES}}$. For $0<\sigma<1$, we have $c<1$ if and only if
\eqref{eq:GE} holds. For $\sigma\geq1$, we have
\[
 \sigma(1-c)=1-\tau(B)\tau(E)+(\sigma-1)(1-\tau(B)^2)>0
\]
because $\tau(B)<1$ and $\tau(E)\leq1$. Thus \eqref{eq:GE} implies
$\overline{\HE}_F\leq c_{\mathrm{CES}}<1$. 
\end{proof}

\phantomsection\label{app:ces-cor}
\begin{proof}[Proof of Corollary~\ref{cor:taste}]
The rows of $B$ are proportional, so $\tau(B) = 0$, and the result follows immediately from Proposition~\ref{prop:GE}.
\end{proof}

\begin{proof}[Proof of Corollary~\ref{cor:ces-gs}]
Since $\tau(B) < 1$ and $\tau(E) \leq 1$, the right-hand side of \eqref{eq:GE} is strictly less than one, so the inequality holds for all $\sigma \geq 1$.
\end{proof}

\subsection{Benchmark Gravity}
\label{app:sec-gravity}

\begin{proof}[Proof of Proposition~\ref{prop:gravity-hilbert}]
Set $N=H=n$, $\sigma=1+a$, $B=K^\top$ and
$E=\diag(\mathbf L)$ in the exchange economy, where
$\mathbf L=(L_i)_{i=1}^n$. At $\p=\mathbf w$, consumer $h$ has
income $w_h L_h$. Destination $h$ spends $X_{ih}(\mathbf w)=w_i
x_{hi}(\mathbf w)$ on goods from origin $i$. Thus aggregate
quantity demanded from $i$ is
\[
 \frac{\sum_h X_{ih}(\mathbf w)}{w_i}
 = w_i^{-(1+a)}\sum_h K_{ih}\frac{w_hL_h}{D_h(\mathbf w)}.
\]
Since aggregate supply is $L_i$, \eqref{eq:ces-map} reduces to
\eqref{eq:gravity-F}.
Positive diagonal scaling preserves Hilbert distances, so $\tau(E)=1$.
With $\tau(B)=\tau(K)<1$, Proposition~\ref{prop:GE} gives
$\overline{\HE}_F\leq c_K<1$. Since $\mathbf w$ is an equilibrium
wage vector if and only if $F(\mathbf w)=\mathbf w$,
Proposition~\ref{prop:GE} also gives existence, uniqueness up to
scale, Lyapunov stability, and the claimed rate of convergence.

Let $\mathbf w^*$ be the equilibrium wage vector with unit geometric
mean. The entries of $\ln\pi(\mathbf w^k)-\ln\mathbf w^*$ sum to
zero, so their largest absolute value is at most their range,
$d_H(\mathbf w^k,\mathbf w^*)$. By \eqref{eq:ray-rate}, this
range is at most $c_K^k d_H(\mathbf w^0,\mathbf w^*)$.
\end{proof}

\paragraph{Trade shares and the convergence bound.}
In \eqref{eq:share}, $V=I_n$, $S=P$ and $W=R$.
By \eqref{eq:ces-elasticity} and Proposition~\ref{prop:calculation},
\[
 \E^F=R\frac{I_n+aP}{1+a},\qquad
 \HE_F(\mathbf w)=\delta\!\left(R\frac{I_n+aP}{1+a}\right).
\]
Write $q_j=w_jL_j/D_j(\mathbf w)$. The two share matrices satisfy
\[
 P=\E^{K^\top}(\mathbf w^{-a}),\qquad R=\E^K(\mathbf q).
\]
Proposition~\ref{prop:calculation} and Lemma~\ref{lem:birkhopf}
give $\delta(P),\delta(R)\leq\tau(K)$. Lemma~\ref{lem:osc-operators}
then yields
\[
 \HE_F(\mathbf w)
 \leq\delta(R)\frac{1+a\delta(P)}{1+a}\leq c_K.
\]
Finally, $X(\mathbf w)=\diag(\mathbf w^{-a})K\diag(\mathbf q)$,
so diagonal-scaling invariance gives $\tau(X(\mathbf w))=\tau(K)$.

\subsection{Universal Gravity}
\label{app:universal-gravity}

Let $\x=\p^{1+\phi+\psi}\odot\mathbf P^{-\psi}$ and $\y=\mathbf P^{-\phi}$,
where $\odot$ denotes Hadamard product.
With $D_{\mathbf c}=\diag(\mathbf c)$, rewrite the self-map $F=(F_1,F_2)$
on $(\mathbb R_{++}^n)^2$ as
\begin{align*}
 F_1(\x,\y)
 &=D_{\mathbf c}^{-1}KD_{\mathbf c}\left(\x^{a_{11}}\odot\y^{a_{12}}\right),\\
 F_2(\x,\y)
 &=K^\top\left(\x^{a_{21}}\odot\y^{a_{22}}\right).
\end{align*}

\begin{lemma}
\label{lem:biject}
Suppose $\phi\neq0$ and $1+\phi+\psi\neq0$.
A price pair $(\p,\mathbf P)$ solves
\eqref{eq:aat1}--\eqref{eq:aat2} if and only if
the corresponding pair $(\x,\y)$ is a fixed point of $F$.
Multiplying both price vectors by $t>0$ gives
\begin{equation}
 (t\p)^{1+\phi+\psi}\odot(t\mathbf P)^{-\psi}=t^{1+\phi}\x,
 \qquad (t\mathbf P)^{-\phi}=t^{-\phi}\y.
 \label{eq:aat-scale-action}
\end{equation}
Thus the price system has a positive solution unique up to common scale
if and only if $F$ has a fixed point unique up to the blockwise scaling
in \eqref{eq:aat-scale-action}.
\end{lemma}

\begin{proof}
Suppose first that $(\p,\mathbf P)$ solves the price system.
Since $\phi\neq0$ and $1+\phi+\psi\neq0$, the change of variables
can be solved uniquely for the prices:
\[
 P_i=y_i^{-1/\phi},\qquad
 p_i=\bigl(x_i y_i^{-\psi/\phi}\bigr)^{1/(1+\phi+\psi)}.
\]
Substituting these prices into \eqref{eq:aat1} and
\eqref{eq:aat2} gives, with the matrix \(A\) in \eqref{eq:A-matrix},
$ x_i= F_{1,i}(\x,\y)$ and $y_i=F_{2,i}(\x,\y)$, respectively.

Conversely, let $(\x,\y)$ be a fixed point of $F$ and substitute $x_j=p_j^{1+\phi+\psi}P_j^{-\psi}$
and $y_j=P_j^{-\phi}$ for every $j$ into $F(\x,\y)=(\x,\y)$.
Multiplying the $i$th equation of the first block by $c_i$ gives
\eqref{eq:aat1}; the $i$th equation of the second block gives
\eqref{eq:aat2}. Thus $(\p,\mathbf P)$ solves the price system.
Applying the change of variables to $(t\p,t\mathbf P)$ gives
\eqref{eq:aat-scale-action}.
\end{proof}

Write $\uu=\x^{a_{11}}\odot\y^{a_{12}}$,
$\mathbf v=\x^{a_{21}}\odot\y^{a_{22}}$, and
$\widetilde K=D_{\mathbf c}^{-1}KD_{\mathbf c}$. Then
$F_1(\x,\y)=\widetilde K\uu$ and $F_2(\x,\y)=K^\top\mathbf v$.
For $t_1,t_2>0$, we have
$F_i(t_1\x,t_2\y)=t_1^{a_{i1}}t_2^{a_{i2}}F_i(\x,\y)$,
so $F$ is multi-homogeneous with matrix $H=A$.

\begin{lemma}\label{lem:lambda}
If $F_1(\x,\y)=\lambda_1\x$ and
$F_2(\x,\y)=\lambda_2\y$ for some \(\lambda_1,\lambda_2>0\), then
$\lambda_1=\lambda_2$.
\end{lemma}

\begin{proof}
Multiplying the two equations of $F$ by $\mathbf v^\top D_{\mathbf c}$
and $\uu^\top D_{\mathbf c}$, respectively, gives
\begin{align*}
 \mathbf v^\top K D_{\mathbf c}\uu
 &=\lambda_1\mathbf v^\top D_{\mathbf c}\x,\\
 \uu^\top D_{\mathbf c}K^\top\mathbf v
 &=\lambda_2\uu^\top D_{\mathbf c}\y.
\end{align*}
The two left-hand sides are equal and hence \(\lambda_1\mathbf v^\top D_{\mathbf c}\x=\lambda_2\uu^\top D_{\mathbf c}\y\). To show \(\lambda_1=\lambda_2\), It remains to prove \(\mathbf v^\top D_{\mathbf c}\x=\uu^\top D_{\mathbf c}\y>0\).
To see this, use
$a_{11}=1+a_{21}$ and $a_{22}=1+a_{12}$ to obtain, for every $i\in N$,
\[
 x_i v_i=x_i^{1+a_{21}}y_i^{a_{22}}
 =x_i^{a_{11}}y_i^{1+a_{12}}=y_i u_i>0.
\]
Hence $\mathbf v^\top D_{\mathbf c}\x
 =\sum_{i\in N}c_i x_i v_i=\sum_{i\in N}c_i y_i u_i=\uu^\top D_{\mathbf c}\y>0$.

\end{proof}

\begin{proof}[Proof of Proposition~\ref{prop:aat}]
Suppose for the moment that $\overline{\HE}^{\mathrm{blk}}_F<1$.
Theorem~\ref{thm:multiray} then gives a unique fixed multi-ray.
By Lemma~\ref{lem:lambda}, the two multipliers of any representative
are equal, say $\lambda_1=\lambda_2=\lambda$. For the homogeneity
matrix $A$ in \eqref{eq:A-matrix}, $I-A$ is singular, with
\[
 \operatorname{range}(I-A)=\operatorname{span}\{\one\},
 \qquad
 \ker(I-A)=\operatorname{span}\{(1+\phi,-\phi)^\top\}.
\]
Hence $(\ln\lambda_1,\ln\lambda_2)^\top
=(\ln\lambda)\one$ belongs to $\operatorname{range}(I-A)$.
By Corollary~\ref{cor:multiraypoint}(i), $F$ therefore has a fixed
point $(\x^*,\y^*)$. The kernel gives all fixed points as
$(t^{1+\phi}\x^*,t^{-\phi}\y^*)$, $t>0$.

By Lemma~\ref{lem:biject}, these blockwise scalings correspond
to multiplying both equilibrium price vectors $\p$ and $\mathbf P$
by the same $t>0$. To establish existence and uniqueness up to scale,
it remains to show that \eqref{eq:gravity-condition} implies
$\overline{\HE}^{\mathrm{blk}}_F<1$.

Since $F_1(\x,\y)=\widetilde K\uu$ and $F_2(\x,\y)=K^\top\mathbf v$,
the chain rule gives
\[
 \begin{aligned}
  d\ln F_1&=\E^{\widetilde K}(\uu)
              \bigl(a_{11}\,d\ln\x+a_{12}\,d\ln\y\bigr),\\
  d\ln F_2&=\E^{K^\top}(\mathbf v)
              \bigl(a_{21}\,d\ln\x+a_{22}\,d\ln\y\bigr).
 \end{aligned}
\]
Holding one block fixed and applying Proposition~\ref{prop:calculation}
to the other gives
\begin{equation}
 \left(\HE^F_{ij}(\x,\y)\right)_{i,j=1}^2 =
 \begin{pmatrix}
     |a_{11}|\delta(\E^{\widetilde K}(\uu))&|a_{12}|\delta(\E^{\widetilde K}(\uu))\\|a_{21}|\delta(\E^{K^\top}(\mathbf v))&|a_{22}|\delta(\E^{K^\top}(\mathbf v))\end{pmatrix}.
 \label{eq:aat-local-block-HE}
\end{equation}
By Lemma~\ref{lem:birkhopf}, the two Doeblin contraction coefficients in
\eqref{eq:aat-local-block-HE} are bounded by
$\tau(\widetilde K)=\tau(K^\top)=\tau(K)$.
Hence $\overline{\HE}^F_{ij}\leq\tau(K)|a_{ij}|$ for every $i,j$.
Applying Proposition~\ref{prop:block-elasticity} with
$U=\tau(K)|A|$ gives $\overline{\HE}^{\mathrm{blk}}_F\leq\tau(K)\rhoo(|A|)<1$.

It remains to prove Lyapunov stability and attractivity.
Since $F$ is continuously differentiable, Corollary~\ref{cor:multiraypoint}(i)
reduces Lyapunov stability to boundedness of $(A^k)$ and
attractivity to convergence of $(A^k)$. Both rows of $A$ sum to
$r=(\psi-\phi)/(1+\phi+\psi)$. Since
$\operatorname{range}(A-I)=\operatorname{span}\{\one\}$ and
$A\one=r\one$, we have $A^{\ell+1}-A^\ell=A^\ell(A-I)=r^\ell(A-I)$.
Summing over $\ell$ gives
\[
 A^k=I+\left(\sum_{\ell=0}^{k-1}r^\ell\right)(A-I),\qquad
 1-r^2=\frac{(1+2\phi)(1+2\psi)}{(1+\phi+\psi)^2}.
\]
Since $A-I\ne0$, $(A^k)$ is bounded if and only if $-1\leq r<1$,
or equivalently, $\phi\ne-1/2$ and $(1+2\phi)(1+2\psi)\geq0$.
At $r=1$ ($\phi=-1/2$), $A^k=I+k(A-I)$ is unbounded.
At $r=-1$ ($\psi=-1/2$), $A^2=I$ but $A\ne I$.
Thus $(A^k)$ converges if and only if $|r|<1$,
or equivalently, $(1+2\phi)(1+2\psi)>0$.
When $|r|<1$, Corollary~\ref{cor:multiraypoint}(i) also gives geometric
convergence to a fixed point of $F$ from every initial vector.
\end{proof}

\paragraph{The sufficient and necessary condition for \(\rho(|A|)=1\).}

Since $I-A$ is singular, $\rhoo(|A|)\geq\rhoo(A)\geq1$.
A direct calculation from \eqref{eq:A-matrix} gives
\[
 \rhoo(|A|)=1
 \quad\Longleftrightarrow\quad
 \begin{aligned}
 &\phi>0,\quad \psi\geq0, &&\text{or}\\
 &\phi\leq-1,\quad \psi\leq-1, &&\text{or}\\
 &\phi=-1,\quad -1<\psi\leq-1/2.
 \end{aligned}
\]
The first two regions are those in \citet[Theorem~1(iii)]{AllenArkolakisTakahashi2020}.
Since $\tau(K)<1$, Proposition~\ref{prop:aat} also covers the third.

\phantomsection\label{app:trade-cost}
\begin{proof}[Proof of Corollary~\ref{cor:trade-cost}]
Since $K_{ij}=t_{ij}^{-\phi}$,
\[
 R(K)=\max_{i,k,j,\ell}
 \left(\frac{t_{ij}t_{k\ell}}{t_{i\ell}t_{kj}}\right)^{-\phi}
 =R(\mathbf t)^{|\phi|}.
\]
For $\phi<0$, the exponent $-\phi$ is already $|\phi|$.
For $\phi>0$, interchanging $i$ and $k$ in the maximum inverts
the fraction, so we can replace $-\phi$ by $\phi$.

Substitute for $R(K)$ in the definition of $\tau(K)$ and clear
the denominator in \eqref{eq:gravity-condition}:
\[
 \rhoo(|A|)\frac{R(\mathbf t)^{|\phi|/2}-1}{R(\mathbf t)^{|\phi|/2}+1}<1
 \quad\Longleftrightarrow\quad
 \bigl(\rhoo(|A|)-1\bigr)R(\mathbf t)^{|\phi|/2}<\rhoo(|A|)+1.
\]
Since $\rhoo(|A|)>1$, divide by $\rhoo(|A|)-1$ and raise both sides
to the power $2/|\phi|$. Thus \eqref{eq:gravity-condition} holds if and only if
\eqref{eq:cost-bound} holds, and Proposition~\ref{prop:aat} applies.
\end{proof}

\bibliography{myreference}

\clearpage
\pdfbookmark[0]{Online Appendix}{online-appendix}
\begin{center}
  {\LARGE Online Appendix to \emph{Hilbert Elasticity}\par}
  \bigskip
  {\large Zhigang Cao \qquad Sijie Wang\par}
  \smallskip
  School of Economics and Management, Beijing Jiaotong University
\end{center}
\bigskip

\newcommand*{\onlinenumber}[1]{%
  \setcounter{#1}{0}%
  \expandafter\def\csname the#1\endcsname{S\arabic{#1}}%
  \expandafter\def\csname theH#1\endcsname{online.\arabic{#1}}}
\onlinenumber{section}
\onlinenumber{lemma}
\onlinenumber{corollary}
\onlinenumber{proposition}
\onlinenumber{equation}

\begingroup
\small
\newcommand{\oaentry}[1]{%
  \noindent\hyperref[#1]{\makebox[2.6em][l]{\ref*{#1}}\nameref*{#1}}%
  \nobreak\dotfill\pageref{#1}\par}
\oaentry{supp: pre}
\oaentry{app:elasticity-calculus}
\oaentry{app:classical-elasticities}
\endgroup

\section{The Geometry of Hilbert's Metric}\label{supp: pre}

\subsection{Oscillation Seminorm and the Space of Rays}
\label{app:osc-rays}

A change of numeraire adds the same constant to every log price.
Applied to a vector of log price changes, the oscillation seminorm
removes this common component and records the largest absolute change
in a log price ratio. The following properties explain why.

\begin{lemma}[Properties of oscillation]\label{lem:osc-properties}
For $\uu,\mathbf v\in\R^m$, $c,\alpha\in\R$, and any $m\times m$
permutation matrix $P$, the following identities and inequality hold.
\begin{enumerate}[label=(\roman*),nosep]
\item $\osc(\uu+c\one)=\osc(\uu)$.
\item $\osc(P\uu)=\osc(\uu)$.
\item $\osc(\alpha\uu)=|\alpha|\osc(\uu)$.
\item $\osc(\uu+\mathbf v)\leq\osc(\uu)+\osc(\mathbf v)$.
\end{enumerate}
\end{lemma}

\begin{proof}
Write $\osc(\uu)=\max_{i,j}|u_i-u_j|$. A common translation leaves
each difference unchanged, and a permutation only reorders the
differences. Multiplication by $\alpha$ scales their absolute values by
$|\alpha|$. Finally, applying the triangle inequality to
$(u_i-u_j)+(v_i-v_j)$ and maximizing over $i,j$ gives (iv).
\end{proof}

Let $\mathbb V_n$ denote the space of positive rays defined in
Section~\ref{sec:pre}. Taking logarithms turns a common rescaling of
$\x$ into a common translation of $\ln\x$. We therefore use the
quotient space
\[
 \mathcal Q_n=\R^n/\operatorname{span}\{\one_n\},
 \qquad
 \langle\uu\rangle=\{\uu+c\one_n:c\in\R\}.
\]
Here $[\x]$ denotes a ray in $\mathbb V_n$ and $\langle\uu\rangle$
denotes an additive class in $\mathcal Q_n$. The oscillation seminorm
on $\R^n$ induces the norm $\|\langle\uu\rangle\|_H=\osc(\uu)$ on
$\mathcal Q_n$. We write $\odot$ for componentwise multiplication.

\begin{lemma}[Logarithmic coordinates, geodesics, and normalization]
\label{lem:hilbert-log-quotient}
The map $[\x]\mapsto\langle\ln\x\rangle$ is a bijective isometry from
$(\mathbb V_n,d_H)$ to $(\mathcal Q_n,\|\cdot\|_H)$. In particular,
$(\mathbb V_n,d_H)$ is a complete geodesic metric space. For any
$\x,\y\gg0$, the curve $\gamma(s)=[\x^{1-s}\odot\y^s]$ satisfies
\[
 d_H(\gamma(s),\gamma(s'))=|s-s'|d_H(\x,\y),
 \qquad s,s'\in[0,1].
\]

Let $\Sigma=\{\x\in\R_{++}^n:x_n=1\}$. Define
$N_\Sigma:\mathbb V_n\to\Sigma$ by $N_\Sigma([\x])=\x/x_n$.
Then $N_\Sigma$ is a bijection.
In particular, $(\Sigma,d_H)$ is a complete metric space.
\end{lemma}

\begin{proof}
Adding a constant to every component leaves oscillation unchanged,
and $\osc(\uu)=0$ if and only if all entries of $\uu$ are equal. Absolute homogeneity
and the triangle inequality therefore make $\|\cdot\|_H$ a norm on
the quotient. The identities $\ln(t\x)=\ln\x+(\ln t)\one$ for $t>0$
and $e^{\uu+c\one}=e^c e^{\uu}$ show that $[\x]\mapsto\langle\ln\x\rangle$ and its
inverse $\langle\uu\rangle\mapsto[e^{\uu}]$ are well defined. Moreover,
\[
 \|\langle\ln\x\rangle-\langle\ln\y\rangle\|_H
 =\osc(\ln\x-\ln\y)=d_H(\x,\y).
\]
The finite-dimensional normed space $\mathcal Q_n$ is complete,
so the isometry implies that $(\mathbb V_n,d_H)$ is complete.
The image of $\gamma(s)$ is the line segment
$(1-s)\langle\ln\x\rangle+s\langle\ln\y\rangle$, which gives the
distance formula by absolute homogeneity.

If $[\y]=[\x]$, then $\y=t\x$ for some $t>0$, so
$\y/y_n=(t\x)/(tx_n)=\x/x_n$. Thus $N_\Sigma([\x])$ is independent
of the representative. Since $t\x\in\Sigma$ if and only if $t=1/x_n$,
$N_\Sigma$ sends each ray to its unique representative in $\Sigma$.
The inverse sends each $\mathbf a\in\Sigma$ to $[\mathbf a]$.
The identity $d_H(\x/x_n,\y/y_n)=d_H(\x,\y)$ shows that
$N_\Sigma$ preserves distances.
Thus every Cauchy sequence in $\Sigma$ corresponds to a Cauchy sequence
of rays. Since $(\mathbb V_n,d_H)$ is complete, these rays converge to
some $[\x]$. Their representatives in $\Sigma$ therefore converge to
$\x/x_n$, proving that $(\Sigma,d_H)$ is complete.
\end{proof}

\subsection{Relation to Standard Norms and Thompson's Metric}
\label{app:standard-norms}

Thompson's metric on $\R_{++}^n$ is
$d_T(\x,\y)=\|\ln\x-\ln\y\|_\infty$.
To compare it with Hilbert's metric, we can minimize the sup norm of
a log difference over common translations. The oscillation norm on
$\mathcal Q_n$ is twice the quotient norm induced by $\|\cdot\|_\infty$.
Its dual is one half of the $\ell_1$-norm on zero-sum vectors.

\begin{lemma}[Quotient and dual norms]\label{lem:semi}
Let $\mathcal Z_n=\{\z\in\R^n:\one^\top\z=0\}$.
For $\x\in\R^n$, put $c^*(\x)=(\max_i x_i+\min_i x_i)/2$. Then
\begin{align*}
 \osc(\x)&=2\min_{c\in\R}\|\x-c\one\|_\infty
          =2\|\x-c^*(\x)\one\|_\infty,\\
 \osc(\x)&=\max_{\substack{\z\in\mathcal Z_n\\\|\z\|_1\leq2}}
               \z^\top\x .
\end{align*}
For every $\z\in\mathcal Z_n$,
\[
 \max_{\osc(\x)\leq1}\z^\top\x=\tfrac12\|\z\|_1 .
\]
\end{lemma}

\begin{proof}
Let $M=\max_i x_i$ and $m=\min_i x_i$. The smallest interval centered at
$c$ that contains all coordinates of $\x$ has radius at least $(M-m)/2$, and
this radius is attained at $c=(M+m)/2$. Thus
\begin{equation*}
    \min_c\|\x-c\one\|_\infty
    =\frac{M-m}{2}
    =\frac12\osc(\x).
\end{equation*}

Now let $\z\in\mathcal Z_n$. Since its positive and negative masses are
equal,
\begin{equation*}
    \sum_{i:z_i>0}z_i
    =
    -\sum_{i:z_i<0}z_i
    =
    \frac12\|\z\|_1.
\end{equation*}
Subtracting $\min_i x_i$ from each coordinate of any feasible $\x$
produces a vector in $[0,1]^n$ without changing $\z^\top\x$.
Conversely, every vector in $[0,1]^n$ has oscillation at most one. Hence
\begin{equation*}
    \max_{\osc(\x)\leq1}\z^\top\x
    =
    \sum_{i:z_i>0}z_i
    =
    \frac12\|\z\|_1,
\end{equation*}
attained by setting $x_i=1$ when $z_i>0$ and $x_i=0$ otherwise.
Conversely, if $\z\in\mathcal Z_n$ and $\frac12\|\z\|_1\leq1$,
subtracting $\min_i x_i$ from each coordinate gives
$\z^\top\x\leq\frac12\|\z\|_1\osc(\x)\leq\osc(\x)$.
Equality is attained by $\z=\mathbf e_{i^*}-\mathbf e_{j^*}$,
where $i^*,j^*$ index a largest and a smallest coordinate of $\x$.
\end{proof}

\begin{lemma}[Relation to Thompson's metric]
\label{prop:quotient-thompson}
For all $\x,\y\in\mathbb R_{++}^n$ and $a>0$,
\[
    d_T(\x,\y)\leq d_H((\x,a),(\y,a))\leq 2d_T(\x,\y).
\]
Moreover,
\begin{equation*}
    d_H(\x,\y)
    =
    2\inf_{t>0}d_T(\x,t\y),
\end{equation*}
where the infimum is attained at
$\ln t^*
    =
    \frac12
    \left(
        \max_i\ln\frac{x_i}{y_i}
        +
        \min_i\ln\frac{x_i}{y_i}
    \right).$
This implies $d_H(\x,\y)\leq2d_T(\x,\y).$
\end{lemma}

\begin{proof}
Put $a_i=\ln x_i-\ln y_i$. Appending the same positive coordinate
adds zero to the list of log ratios. Let $M=\max\{0,\max_i a_i\}$
and $m=\min\{0,\min_i a_i\}$. The augmented Hilbert distance is
$M-m$, whereas $d_T(\x,\y)=\max\{M,-m\}$. Since $M$ and $-m$ are
nonnegative, their sum lies between their maximum and twice their maximum.

For the second claim, put $c=\ln t$. Then
\(    d_T(\x,t\y)
    =
    \max_i|a_i-c|.
\)
Minimizing this radius over $c$ gives
$\frac12(\max_i a_i-\min_i a_i),$
attained at $c=(\max_i a_i+\min_i a_i)/2$. The range of the $a_i$ is
exactly $d_H(\x,\y)$, proving the identity. Setting $t=1$ gives
$d_H(\x,\y)\leq2d_T(\x,\y)$.
\end{proof}

Thompson's distance measures the largest absolute log change.
When only relative quantities matter, the minimizing scale
$t^*$ removes the common component. Twice the largest remaining
absolute log change gives Hilbert's distance.

\paragraph{Convergence without homogeneity.}
Let $F:\R_{++}^n\to\R_{++}^n$ be ray-preserving with
$c=\overline{\HE}_F<1$. A sufficient condition for convergence
to a fixed point, even without homogeneity or differentiability, is
\[
 \min_i F_i(\x)/x_i\leq1\leq\max_i F_i(\x)/x_i
 \qquad\text{for every }\x\gg0.
\]
To see why, let $m$ and $M$ be the smallest and largest values of
$\ln(F_i(\x)/x_i)$. Then $m\leq0\leq M$ if and only if
$\max\{|m|,|M|\}\leq M-m$, that is,
$d_T(F(\x),\x)\leq d_H(F(\x),\x)$.
On the unique fixed ray in Theorem~\ref{thm:ray}, the right-hand
side is zero, so every vector on the ray is a fixed point of $F$.
For any $\x^0\gg0$,
\[
 d_T(\x^{k+1},\x^k)\leq d_H(\x^{k+1},\x^k)
 \leq c^k d_H(\x^1,\x^0).
\]
Summing from $k$ onward shows that $\ln\x^k$ converges to some
$\ln\x^\infty$ with
$d_T(\x^k,\x^\infty)\leq c^k d_H(\x^1,\x^0)/(1-c)$.
By \eqref{eq:ray-rate}, $\x^\infty$ lies on the fixed ray.
Finally, for any fixed point $\y$,
$d_H(\x^1,\x^0)\leq(1+c)d_H(\x^0,\y)$.
Summing from time zero therefore gives
$\sup_{k\geq0}d_T(\x^k,\y)\to0$ as $\x^0\to\y$,
which proves Lyapunov stability.

For a homogeneous map, the condition above requires $r=1$.
Indeed, if $r\ne1$, one can choose $t>0$ so that
$F_i(t\x)/(tx_i)=t^{r-1}F_i(\x)/x_i>1$ for every $i$.

\subsection{The Induced Operator Norm}
\label{app:matrix-tools}

Let $A\in\R^{m\times n}$. The formula
$\bar A\langle\uu\rangle=\langle A\uu\rangle$ defines a linear map
from $\mathcal Q_n$ to $\mathcal Q_m$ if and only if
$A\one_n=k_A\one_m$ for some $k_A\in\R$. Indeed, replacing $\uu$ by
$\uu+c\one_n$ changes its image by $cA\one_n$. Under this condition,
$\|A\|_{\osc}$ is the operator norm of $\bar A$.
It is a seminorm on the original matrices, since every matrix of the
form $\one_m\mathbf v^\top$ induces the zero map.

By Lemma~\ref{lem:row-difference}, $\|A\|_{\osc}$ equals the
row-difference coefficient $\delta(A)$ in \eqref{eq:dobrushin}.
Using $|a-b|=a+b-2\min\{a,b\}$ and the common row sum yields
\[
 \|A\|_{\osc}=\frac12\max_{r,s}\sum_j |A_{rj}-A_{sj}|
 =k_A-\min_{r,s}\sum_j\min\{A_{rj},A_{sj}\}.
\]
For a row-stochastic matrix, this is one minus the minimum overlap
between two rows.

\begin{lemma}[Products and linear combinations]\label{lem:osc-operators}
Let $A,C\in\R^{m\times n}$ and $B\in\R^{n\times p}$,
where $m,n,p\geq2$. Assume that each matrix has constant row sums.
The constants may differ across matrices.
For all $\alpha,\beta\in\R$,
\begin{align*}
 \|AB\|_{\osc}&\leq\|A\|_{\osc}\|B\|_{\osc},\\
 \|\alpha A+\beta C\|_{\osc}
 &\leq|\alpha|\|A\|_{\osc}+|\beta|\|C\|_{\osc}.
\end{align*}
\end{lemma}

\begin{proof}
The row sums of the two matrices on the left are $k_Ak_B$ and
$\alpha k_A+\beta k_C$, respectively. Their induced maps are
$\bar A\bar B$ and $\alpha\bar A+\beta\bar C$. The inequalities follow
from submultiplicativity, absolute homogeneity and the triangle
inequality for operator norms on the quotient spaces.
\end{proof}

\section{Calculating and Bounding Hilbert Elasticity}
\label{app:elasticity-calculus}

There are two ways to bound the response of relative outputs to
relative inputs. We can follow a finite change through each operation
that defines the map, or we can bound its partial elasticities at every
input.

\subsection{Calculus Rules}
\label{app:arc-rules}

We write $F^{\odot\alpha}(\x)=(F_i(\x)^\alpha)_{i=1}^m$ for a
componentwise power and $F^k$ for the $k$-fold iterate of a
self-map. The following rules apply to arc elasticities and require
no differentiability.

\begin{proposition}\label{prop:calculus}
Let $F:\R_{++}^n\to\R_{++}^m$ be ray-preserving and
$\y,\z\in\R_{++}^n$ satisfy $\y\not\sim\z$.
\begin{enumerate}[label=(\roman*),nosep]
\item For any $g:\R_{++}^n\to\R_{++}$ and fixed
$\bm\beta\in\R_{++}^m$, let $\widetilde F_i(\x)=g(\x)\beta_iF_i(\x)$.
Then $\HE_{\widetilde F}(\y,\z)=\HE_F(\y,\z)$.
\item For any $m\times m$ permutation matrix $P$,
$\HE_{PF}(\y,\z)=\HE_F(\y,\z)$.
\item For any $\alpha\in\R$,
$\HE_{F^{\odot\alpha}}(\y,\z)=|\alpha|\HE_F(\y,\z)$.
\item For any ray-preserving $G:\R_{++}^n\to\R_{++}^m$,
\[
 \HE_{F\odot G}(\y,\z)\leq\HE_F(\y,\z)+\HE_G(\y,\z).
\]
\item For any ray-preserving $H:\R_{++}^m\to\R_{++}^{\ell}$ with $\ell\geq2$,
\[
 \HE_{H\circ F}(\y,\z)=
 \begin{cases}
 \HE_H(F(\y),F(\z))\,\HE_F(\y,\z),&F(\y)\not\sim F(\z),\\
 0,&F(\y)\sim F(\z).
 \end{cases}
\]
\end{enumerate}
\end{proposition}

\begin{proof}
For any positive map $T$ defined on $\R_{++}^n$, write
$\Delta_T=\ln T(\y)-\ln T(\z)$. Direct calculation gives
\begin{align*}
 \Delta_{\widetilde F}&=\Delta_F+(\ln g(\y)-\ln g(\z))\one_m,
 &\Delta_{PF}&=P\Delta_F,\\
 \Delta_{F^{\odot\alpha}}&=\alpha\Delta_F,
 &\Delta_{F\odot G}&=\Delta_F+\Delta_G .
\end{align*}
These identities also hold for proportional inputs. In that case
$\Delta_F$ and $\Delta_G$ are constant vectors, so all four transformed
maps preserve rays. For nonproportional inputs, apply
Lemma~\ref{lem:osc-properties}(i)--(iv), respectively, to these
identities and divide by $d_H(\y,\z)>0$.

The composition preserves rays because $F$ and $H$ do. If
$F(\y)\sim F(\z)$, the outputs of $H\circ F$ are proportional and
the arc elasticity vanishes. Otherwise, the intermediate distance is
positive and
\begin{align*}
 \HE_{H\circ F}(\y,\z)
 &=\frac{d_H(H(F(\y)),H(F(\z)))}{d_H(F(\y),F(\z))}
   \frac{d_H(F(\y),F(\z))}{d_H(\y,\z)}\\
 &=\HE_H(F(\y),F(\z))\,\HE_F(\y,\z).
 \qedhere
\end{align*}
\end{proof}

These rules also give global bounds. For example, if $F$ and $G$
have finite global Hilbert elasticities, then applying (iii) with
$\alpha=-1$ and then (iv) gives
\[
 \overline{\HE}_{F\odot G^{\odot(-1)}}
 \leq \overline{\HE}_F+\overline{\HE}_G .
\]
This inequality will let us bound the response of a vector of ratios
by treating the numerator and denominator separately.

\subsection{Differentiable Mappings}
\label{app:differentiable-maps}

A proportional change in inputs leaves every output ratio unchanged.
The next lemma expresses this restriction in terms of partial elasticities.

\begin{lemma}[Row sums of the elasticity matrix]\label{lem:general-euler}
If $F:\R_{++}^n\to\R_{++}^m$ is continuously differentiable and ray-preserving, then
$\E^F(\x)\one_n=k^F(\x)\one_m$ for some scalar $k^F(\x)$ at every
$\x\gg0$.
\end{lemma}

\begin{proof}
For any two output indices $r,s$, ray preservation makes
$\ln F_r(t\x)-\ln F_s(t\x)$ constant for $t>0$.
Differentiating with respect to $t$ at $t=1$ gives
$\sum_j\E^F_{rj}(\x)=\sum_j\E^F_{sj}(\x)$.
\end{proof}

When $F$ is homogeneous of degree $r$, Euler's theorem gives
$k^F(\x)=r$. For a general ray-preserving map, the common row sum
may depend on $\x$. In either case, Proposition~\ref{prop:calculation}
gives
\[
 \overline{\HE}_F=\sup_{\x\gg0}\HE_F(\x)
 =\sup_{\x\gg0}\delta\bigl(\E^F(\x)\bigr).
\]
To see why local responses suffice, join $\y$ and $\z$ by the
geodesic in Lemma~\ref{lem:hilbert-log-quotient}. Integrating the
elasticity matrix along its log segment bounds the arc elasticity by
the supremum of point elasticities on that segment. Conversely, every
point elasticity is a limit superior of arc elasticities. Appendix~\ref{app:th1pf}
gives the full argument.

\subsection{Nonnegative Matrices and Their Powers}
\label{app:nonnegative-linear}

\paragraph{Contraction in one step.}
Let $A=(a_{ij})\in\R_+^{m\times n}$ have no zero row, so that
$A\x\gg0$ for every $\x\gg0$. Strict positivity of $A$ is not
necessary for contraction. The sufficient and necessary  condition for $ \tau(A)<1$ is {every nonzero column of $A$ is strictly positive.}

For example, the third column of
$A=\left(\begin{smallmatrix}2&1&0\\1&2&0\end{smallmatrix}\right)$
contributes to neither sum. Deleting it leaves $R(A)=4$ and
$\tau(A)=1/3$. By contrast, if $A$ has no zero column, as is the
case for the endowment matrix in Section~\ref{sec:ces}, a single
zero entry implies $\tau(A)=1$.

To prove the equivalence and complete the proof of
Lemma~\ref{lem:birkhopf}, recall from Proposition~\ref{prop:calculation}
that $\overline{\HE}_A=\sup_{\x\gg0}\delta(\E^A(\x))$, where
$\E^A_{ij}(\x)=a_{ij}x_j/(A\x)_i$. Each row consists of shares
that sum to one, so $\delta(\E^A(\x))\leq1$.

Suppose first that every nonzero column is strictly positive.
Deleting a zero column leaves $R(A)$ unchanged and simply removes
a zero column from $\E^A(\x)$. The $\ell_1$ distances between rows
are unchanged, and the remaining coordinates of $\x$ range over all
positive values. Thus deleting zero columns leaves both $\tau(A)$
and $\overline{\HE}_A$ unchanged. If at least two columns remain,
the Birkhoff--Hopf theorem for strictly positive matrices gives
$\overline{\HE}_A=\tau(A)<1$. If only one remains, $R(A)=1$ and
all rows of $\E^A(\x)$ coincide, so both coefficients are zero.

Now suppose that $a_{ij}>0=a_{sj}$ for some $i,s,j$.
Choose $k$ with $a_{sk}>0$. The cross-ratio with numerator
$a_{ij}a_{sk}$ has denominator $a_{ik}a_{sj}=0$, so $\tau(A)=1$.
As $x_j\to\infty$ with all other coordinates fixed,
the share of $x_j$ in $(A\x)_i$ tends to one, whereas its share
in $(A\x)_s$ remains zero. The $\ell_1$ distance between these
two rows of $\E^A(\x)$ therefore tends to two.
Hence $\overline{\HE}_A=\tau(A)=1$.

\paragraph{Contraction after several steps.}
For a square nonnegative matrix $A$ with no zero row, contraction
may take more than one step. For example, consider
\[
 A=\begin{pmatrix}0&1\\1/2&1/2\end{pmatrix},
 \qquad
 A^2=\begin{pmatrix}1/2&1/2\\1/4&3/4\end{pmatrix}.
\]
The first coordinate of $A\x$ depends only on $x_2$, whereas
both coordinates of $A^2\x$ depend on both $x_1$ and $x_2$.
Thus $\tau(A)=1$ but $\tau(A^2)<1$.

More generally, suppose $\tau(A^\ell)<1$ for some integer $\ell\geq1$.
This holds, in particular, if $A$ is primitive, meaning that some
power of $A$ is strictly positive.
Theorem~\ref{thm:ray} applied to $A^\ell$ gives a unique fixed ray
$[\x^*]$. Since $A^\ell(A\x^*)=A(A^\ell\x^*)$, the ray $[A\x^*]$
is also a fixed ray of $A^\ell$. Uniqueness then gives
$A\x^*=\lambda\x^*$ for some $\lambda>0$. Conversely, every fixed ray of $A$
is a fixed ray of $A^\ell$, so $[\x^*]$ is the unique fixed ray of $A$.

To see why the entire sequence converges to this ray, write
$k=q\ell+j$ for $k\geq\ell$, with $q\geq1$ and $0\leq j<\ell$.
Each group of $\ell$ steps contracts Hilbert distance by a factor
of at most $\tau(A^\ell)$.
The remaining $j$ steps cannot increase the distance to $[\x^*]$,
since $A\x^*\sim\x^*$ and $\tau(A)\leq1$. Thus for all \(\x\gg0,\)
\[
 d_H(A^k\x,\x^*)\leq d_H((A^\ell)^q\x,\x^*)
 \leq \tau(A^\ell)^q d_H(\x,\x^*)\longrightarrow0.
\]

\section[Comparisons with Classical Elasticities of Substitution]{Comparisons with Classical Elasticities of Substitution}
\label{app:classical-elasticities}

With two goods and utility held fixed, relative demand depends on a
single price ratio. With more goods, several relative prices may
change together. We show how the Hilbert elasticity of compensated
demand captures the largest response to such changes and how to
recover it from pairwise Morishima elasticities.

\subsection{Two Goods and Hicks Elasticity}
\label{app:two-good-hicks}

\begin{corollary}
\label{cor:2d_HE}
Let $F=(F_1,F_2):\mathbb R_{++}^2\to\mathbb R_{++}^2$ be continuously differentiable and ray-preserving. Then
\begin{equation*}
 \HE_F(\x)
 =\left|
   \frac{\D\ln(F_1(\x)/F_2(\x))}
        {\D\ln(x_1/x_2)}
  \right|.
\end{equation*}
\end{corollary}

\begin{proof}
By Proposition~\ref{prop:calculation}, the Hilbert point elasticity
in two dimensions is half the $\ell_1$ distance between the two
rows of the elasticity matrix. Thus
\[
 \HE_F(\x)
 =\frac12\left(
   \bigl|\E^F_{11}(\x)-\E^F_{21}(\x)\bigr|
   +\bigl|\E^F_{12}(\x)-\E^F_{22}(\x)\bigr|
 \right).
\]
Write $u_1=\ln x_1$, $u_2=\ln x_2$, and $v=u_1-u_2$.
Since $\x=x_2(e^v,1)$ and $F$ is ray-preserving, \(F_1(\x)/F_2(\x)=F_1(e^v,1)/F_2(e^v,1)\). Define
$g:\R\to\R$ by $g(v)=\ln\bigl(F_1(e^v,1)/F_2(e^v,1)\bigr)$. Then
\[
 \ln\frac{F_1(e^{u_1},e^{u_2})}{F_2(e^{u_1},e^{u_2})}
 =g(u_1-u_2).
\]

Differentiate this identity with respect to $u_1$, holding $u_2$
fixed. The derivatives of $\ln F_1$ and $\ln F_2$ on the left are
$\E^F_{11}(\x)$ and $\E^F_{21}(\x)$. The derivative on the right is
$g'(v)$. Thus $\E^F_{11}(\x)-\E^F_{21}(\x)=g'(v)$.
Holding $u_1$ fixed instead, $u_1-u_2$ decreases one for one
as $u_2$ increases. Hence
$\E^F_{12}(\x)-\E^F_{22}(\x)=-g'(v)$.
Substituting into the row-difference formula gives
$\HE_F(\x)=\tfrac12(|g'(v)|+|-g'(v)|)=|g'(v)|$.
By definition, $g'(v)$ is the derivative of $\ln(F_1(\x)/F_2(\x))$
with respect to $v=\ln(x_1/x_2)$, as claimed.
\end{proof}

We next relate this formula to the Hicks elasticity of substitution
between two factors of production. Let $f:\R_{++}^2\to\R_{++}$ be
a $C^2$, strictly quasiconcave production function, homogeneous of
degree one, with $\nabla f\gg0$. Write $f_i$ and $f_{ij}$ for its
first and second partial derivatives. Along an isoquant $f(\x)=u$,
define the Hicks elasticity by
\[
 \sigma_f(\x)=
 \left.\frac{\D\ln(x_1/x_2)}{\D\ln(f_2(\x)/f_1(\x))}\right|_{f(\x)=u}
\]
whenever this inverse derivative is finite.

\begin{proposition}
\label{prop:hicks}
Under the preceding assumptions, the marginal-product map $F=\nabla f$
preserves rays and
\[
 \HE_{\nabla f}(\x)=
 \left|\frac{f(\x)f_{12}(\x)}{f_1(\x)f_2(\x)}\right|.
\]
If $f_{12}(\x)\ne0$, then
$\sigma_f(\x)=f_1(\x)f_2(\x)/(f(\x)f_{12}(\x))$ and
$\HE_{\nabla f}(\x)=|1/\sigma_f(\x)|$.
\end{proposition}

\begin{proof}
Degree-one homogeneity of $f$ makes $\nabla f$ homogeneous of degree
zero. Thus the marginal-product ratio depends only on $x_1/x_2$.
Each ray intersects the isoquant $f(\x)=u$ at $u\x/f(\x)$, so varying
the ratio along the isoquant gives the same derivative as varying
$x_1$ with $x_2$ fixed. By Euler's identities,
$x_1f_{11}+x_2f_{12}=0$ and $x_1f_1+x_2f_2=f$. Hence
\[
 \frac{\D\ln(f_2/f_1)}{\D\ln(x_1/x_2)}
 =\frac{x_1f_{12}}{f_2}-\frac{x_1f_{11}}{f_1}
 =\frac{ff_{12}}{f_1f_2}.
\]
Corollary~\ref{cor:2d_HE} gives the first formula. Taking the
reciprocal when $f_{12}\ne0$ gives the second. If $f_{12}=0$, the
Hilbert elasticity is zero and the inverse derivative is not finite.
\end{proof}

The degree-one assumption matters for the formula involving second
derivatives. If $f$ is instead homogeneous of degree $r>0$, Euler's
identities become $x_1f_{11}+x_2f_{12}=(r-1)f_1$ and
$x_1f_1+x_2f_2=rf$. The same calculation gives
$\HE_{\nabla f}=|rff_{12}/(f_1f_2)-(r-1)|$.

For marginal products, Hilbert elasticity measures the response of
relative marginal products to relative quantities. For compensated
demand, it measures the response of relative quantities to relative
prices.

\subsection{Multiple Goods and Morishima Elasticities}
\label{app:morishima}

Fix an attainable utility level $u$. Let the expenditure function
$c(\cdot,u):\mathbb R_{++}^n\to\mathbb R_{++}$ be twice continuously differentiable,
concave, and homogeneous of degree one in prices. Suppose that Hicksian
demand $\hicks(\cdot,u)=\nabla_{\p}c(\cdot,u)$ maps $\mathbb R_{++}^n$ into
$\mathbb R_{++}^n$. Its compensated price-elasticity matrix
$\E^{\hicks}(\p,u)\in\R^{n\times n}$ has entries
\begin{equation*}
    \E^{\hicks}_{ik}(\p,u) =
    \frac{\partial\ln h_i(\p,u)}{\partial\ln p_k}.
\end{equation*}
Price homogeneity of degree zero implies that every row of $\E^{\hicks}$ sums to zero.

The Hilbert elasticity of substitution is the Hilbert point elasticity of
the price map $\p\mapsto\hicks(\p,u)$ at fixed utility $u$.
In the Morishima matrix $M(\p,u)\in\R^{n\times n}$, set $M_{jj}=0$. For $i\ne j$,
the second index identifies the price varied, with utility and all
other prices held fixed \citep{Morishima1967,BlackorbyRussell1989}.
Thus
\[
 M_{ij}(\p,u)=\mathrm{MES}_{ij}(\p,u)
 =\frac{\partial\ln(h_i(\p,u)/h_j(\p,u))}{\partial\ln p_j}
 =\E^{\hicks}_{ij}(\p,u)-\E^{\hicks}_{jj}(\p,u).
\]

\begin{proposition}
\label{prop:morishima-envelope}
The Hilbert elasticity of substitution equals the row-difference
coefficient of the Morishima matrix. In the notation of \eqref{eq:dobrushin},
\[
 \HE_{\hicks(\cdot,u)}(\p)=\delta(M(\p,u))
 =\frac12\max_{i,j}\sum_k |M_{ik}(\p,u)-M_{jk}(\p,u)|.
\]
Hence $|M_{ij}(\p,u)|\leq\HE_{\hicks(\cdot,u)}(\p)$ for every $i\ne j$.
With two goods, both $|M_{12}|$ and $|M_{21}|$ attain this bound,
which equals the two-good Hicks elasticity of substitution measured
from compensated demand.
\end{proposition}

\begin{proof}
Fix $(\p,u)$. Column $k$ of $M$ is obtained by subtracting the same
own-price elasticity $\E^{\hicks}_{kk}$ from every entry of column $k$
of $\E^{\hicks}$. This leaves all row differences unchanged, since
\[
 M_{ik}-M_{jk}
 =(\E^{\hicks}_{ik}-\E^{\hicks}_{kk})
  -(\E^{\hicks}_{jk}-\E^{\hicks}_{kk})
 =\E^{\hicks}_{ik}-\E^{\hicks}_{jk}.
\]
Since the rows of $\E^{\hicks}$ sum to zero, the rows of $M$ have
the same sum, $-\sum_k\E^{\hicks}_{kk}$. Hence Lemma~\ref{lem:row-difference}
applies to $M$ even when its entries have different signs.
Proposition~\ref{prop:calculation} now gives
$\HE_{\hicks(\cdot,u)}(\p)=\delta(\E^{\hicks})=\delta(M)$.
Each row difference sums to zero, so the absolute value of any one
entry is at most half the sum of its absolute entries. Taking that
entry in column $j$ gives $|M_{ij}-M_{jj}|=|M_{ij}|\leq\delta(M)$.

With two goods, the entries of the row difference are opposites.
Write $c_i=h_i$ and $c_{ij}=\partial h_i/\partial p_j$.
Euler's identities $p_1c_1+p_2c_2=c$ and
$p_1c_{12}+p_2c_{22}=0$ imply
\[
 M_{12}=M_{21}=\frac{cc_{12}}{c_1c_2}\geq0,
\]
where the inequality follows from concavity, since $c_{22}\leq0$.
At fixed utility, $h_1/h_2$ depends only on $p_2/p_1$, so $M_{12}$
is precisely $\D\ln(h_1/h_2)/\D\ln(p_2/p_1)$. This is the
compensated two-good Hicks elasticity, and it equals $\delta(M)$.
\end{proof}

An off-diagonal entry of $M$ measures how compensated demand for $i$
changes relative to demand for $j$ when only $p_j$ rises. For relative spending, the corresponding
elasticity of $p_i h_i/(p_j h_j)$ is
$M_{ij}-1$. The full matrix answers a different question. Allow all prices
to move, and normalize the direction of log-price change so that its
largest and smallest components differ by one. Then $\delta(M)$ is the largest possible absolute
first-order change in any log demand ratio. It can therefore be
computed from a table of compensated Morishima elasticities evaluated
at the same prices and utility, without assuming CES preferences.

\paragraph{When the pairwise bound is strict.}
Consider four goods consumed in two fixed-proportion pairs. Write
$a=\min\{x_1,x_2\}$ and $b=\min\{x_3,x_4\}$, and let
\[
 U(\x)=(a^{1/3}+b^{1/3})^3 .
\]
At positive prices, a cost-minimizing consumer buys equal quantities
within each pair. The prices of the two pairs are $P=p_1+p_2$ and
$Q=p_3+p_4$. For $S=P^{-1/2}+Q^{-1/2}$, H\"older's inequality gives
$U(\x)\leq(Pa+Qb)S^2$. Equality holds at
$(a,b)=uS^{-3}(P^{-3/2},Q^{-3/2})$, which attains utility $u>0$.
Thus $c(\p,u)=uS^{-2}$ and $h_1/h_3=(Q/P)^{3/2}$.

At $\p=\one_4$, raising one price changes its pair's price by half as
much in percentage terms. Hence $M_{ij}=0$ within a pair and
$M_{ij}=3/4$ across pairs. The first and third rows of $M$ differ by
$(-3,-3,3,3)/4$, and the rows within each pair coincide. By
Proposition~\ref{prop:morishima-envelope},
\[
 \max_{i\ne j}|M_{ij}|=\frac34
 \quad<\quad \HE_{\hicks(\cdot,u)}(\one_4)=\frac32 .
\]
Raising $p_3$ and $p_4$ together by the same proportion, with $p_1$
and $p_2$ fixed, attains the larger response. The price of the
second pair rises by that same proportion.

\subsection{CES Preferences and Technologies}
\label{app:ces-duality}

Let $n\geq2$, $\rho<1$, and $\sigma=1/(1-\rho)$. For positive
weights $\alpha_i$ with $\sum_i\alpha_i=1$, define
\[
 f_\rho(\x)=
 \begin{cases}
 \bigl(\sum_i\alpha_i x_i^\rho\bigr)^{1/\rho},&\rho\ne0,\\
 \prod_i x_i^{\alpha_i},&\rho=0 .
 \end{cases}
\]
For consumer $h$ in Section~\ref{sec:ces}, take $n=N$ and
\[
 \alpha_i=\frac{\beta_{hi}^{1/\sigma}}{\sum_j\beta_{hj}^{1/\sigma}}.
\]
For $\sigma\ne1$, this normalization only rescales utility.
As $\sigma\to1$, the normalized representation converges to
Cobb--Douglas utility with weights $\beta_{hi}/\sum_j\beta_{hj}$.
The limiting preferences are thus well defined even when the
original taste parameters do not sum to one.

Let $c_\rho(\p,u)$ be the minimum expenditure at prices $\p$ required
to attain $f_\rho(\x)\geq u$. Its unit cost is
\[
 q_\rho(\p)=
 \begin{cases}
  \bigl(\sum_i\alpha_i^\sigma p_i^{1-\sigma}\bigr)^{1/(1-\sigma)},
      &\rho\ne0,\\
  \prod_i(p_i/\alpha_i)^{\alpha_i},&\rho=0 .
 \end{cases}
\]

\begin{proposition}\label{prop:HE_CES}
For every $\x,\p\in\R_{++}^n$ and $u>0$,
\[
 \HE_{\nabla f_\rho}(\x)=1-\rho=\frac1\sigma,
 \qquad
 \HE_{\nabla_{\p}c_\rho(\cdot,u)}(\p)=\sigma.
\]
\end{proposition}

\begin{proof}
Differentiating each branch of $f_\rho$ gives
\[
 \partial_i f_\rho(\x)=\alpha_i f_\rho(\x)^{1-\rho}x_i^{\rho-1}.
\]
To verify the cost formula, write $q=q_\rho(\p)$ and set
$z_i=u\alpha_i^\sigma(q/p_i)^\sigma$. Substitution gives
\[
 f_\rho(\z)=u,\qquad \p^\top\z=uq,\qquad
 \nabla f_\rho(\z)=\p/q .
\]
By concavity of $f_\rho$, every feasible $\x$ satisfies
\[
 0\leq f_\rho(\x)-f_\rho(\z)\leq\p^\top(\x-\z)/q .
\]
Thus $\z$ minimizes expenditure and $c_\rho(\p,u)=uq_\rho(\p)$.
Differentiating this expression gives
$h_i(\p,u)=\partial c_\rho(\p,u)/\partial p_i=z_i$.
In particular, at $\rho=0$ these derivatives are
$\partial_i f_0=\alpha_i f_0/x_i$ and $h_i=\alpha_i c_0/p_i$.

In each map, a positive factor common to all components and fixed
positive weights multiply a componentwise power. By
Proposition~\ref{prop:calculus}(i) and (iii), the arc elasticities
are $|\rho-1|$ and $|-\sigma|$, respectively, for every pair of
distinct rays. The point elasticities have the same values.
\end{proof}

For CES functions the responses of relative marginal products to
relative quantities and of relative compensated demands to relative
prices are reciprocal in magnitude. Both magnitudes equal one in the
Cobb--Douglas case.

\end{document}